\pdfoutput=1
\documentclass[aps,prd,twocolumn,preprintnumbers,nofootinbib,superscriptaddress,amsmath]{revtex4-2}

\usepackage{graphicx}
\usepackage{amsmath}
\usepackage{amssymb}
\usepackage{amsfonts}
\usepackage[colorlinks]{hyperref}
\usepackage{url}
\usepackage[dvipsnames]{xcolor}
\usepackage{bm}
\usepackage{array}
\usepackage{placeins}
\usepackage{bbold}
\usepackage{algorithm}
\usepackage{algpseudocode}
\usepackage[normalem]{ulem}
\usepackage{xspace}
\usepackage{orcidlink}
\usepackage{subcaption}
\usepackage[font=small]{caption}
\usepackage{ragged2e}

\definecolor{dodgerblue}{HTML}{1E90FF}
\definecolor{crimson}{HTML}{DC143C}
\definecolor{auwien}{HTML}{8B64DD}

\hypersetup{
    colorlinks=true,
    linkcolor=auwien,
    filecolor=auwien,
    citecolor=auwien,
    urlcolor=auwien,
}

\newcommand{\ssout}[1]{}

\def\d{\mathrm{d}}
\newcommand{\rmi}{\mathrm{i}}
\newcommand{\rme}{\operatorname{e}}
\allowdisplaybreaks[4]

\newcommand{\uvec}[1]{\bm{\hat{#1}}}

\newcommand{\ord}[1]{\mathcal{O} \left( #1 \right)}
\newcommand{\D}{\mathcal{D}}
\newcommand{\av}[1]{\left\langle #1 \right\rangle}

\newcommand{\pyEFPE}{\texttt{pyEFPE}\xspace}
\newcommand{\pyEFPEHM}{\texttt{pyEFPEHM}\xspace}

\newcommand{\gweccentricity}{\texttt{gw\_eccentricity}\xspace}
\newcommand{\AEI}{\affiliation{Max Planck Institute for Gravitational Physics (Albert Einstein Institute), D-14476 Potsdam, Germany}}

\begin{document}
\makeatother

\title{Completing the radiation reaction dynamics of eccentric precessing compact binaries at the second post-Newtonian order}

\author{Gonzalo Morras \orcidlink{0000-0002-9977-8546}}
\email{gonzalo.morras@aei.mpg.de}
\AEI

\date{\today}

\begin{abstract}

Compact binaries are among the best laboratories to test general relativity, and those with precessing spins have a particularly rich phenomenology. However, for more than a decade, the orbit-averaged post-Newtonian (PN) equations that describe precessing binaries without assuming quasi-circular orbits have predicted that in-plane spins make even circular binaries eccentric, contradicting results in the test-mass limit. We show that this eccentricity is an artifact, and that the equations miss two subtle effects of radiation reaction, already at 2PN order. First, part of the angular momentum radiated in gravitational waves is drawn from the spins rather than from the orbit, through a radiation-reaction torque whose omission produces the eccentricity. Second, radiation reaction changes the spin-induced oscillation of the orbital angular momentum, whose mean defines the orbital elements. With the torque, circular orbits remain circular at this order, and the corrected equations recover, for circular orbits, the results derived assuming quasi-circular orbits and, for a test mass, those of black-hole perturbation theory. We test the torque with numerical-relativity simulations of precessing binaries, and find both the eccentricity decay that it predicts and the imbalance between radiated angular momentum and energy that it requires. Waveform models that assume quasi-circular orbits are unaffected, but in eccentric precessing ones the missing torque causes a dephasing that grows with the length of the inspiral. At leading order, it scales as the squared difference of the reduced in-plane spins and inversely with the symmetric mass ratio. The resulting mismatches for LIGO A+, the Einstein Telescope and LISA scale approximately as the square of this dephasing. Their medians are of order $10^{-4}$, and they exceed $10^{-2}$ in up to $7\%$ of the binaries we consider.

\end{abstract}
\maketitle

%%%%%%%%%%%%%%%%%%%%%%%%%%%%%
\section{Introduction}
\label{sec:intro}
%%%%%%%%%%%%%%%%%%%%%%%%%%%%%

Compact binaries are among the best laboratories to test general relativity, from the orbital decay of binary pulsars~\cite{Taylor:1982zz,Kramer:2021jcw,Freire:2024adf} to the gravitational waves (GWs) emitted by coalescing binaries~\cite{LIGOScientific:2016lio,LIGOScientific:2026oim,Yunes:2025xwp}. The LIGO-Virgo-KAGRA Collaboration~\cite{LIGOScientific:2014pky,VIRGO:2014yos,KAGRA:2020tym} has observed GWs from hundreds of compact-binary coalescences~\cite{LIGOScientific:2018mvr,LIGOScientific:2020ibl,LIGOScientific:2021usb,KAGRA:2021vkt,LIGOScientific:2025slb,LIGOScientific:2026wfs}. Spin precession and orbital eccentricity carry information on how these binaries formed~\cite{Samsing:2013kua,Rodriguez:2016vmx,Rodriguez:2018pss,Gerosa:2021mno,Stegmann:2025clo}, and both are starting to be observed. Some binaries have spins misaligned with the orbital angular momentum~\cite{LIGOScientific:2025brd,LIGOScientific:2026ctl}, and several events show signs of orbital eccentricity~\cite{Romero-Shaw:2020thy,Gayathri:2020coq,Romero-Shaw:2022xko,Gupte:2024jfe,Planas:2025jny,Romero-Shaw:2025vbc,Xu:2025ajj,Pompili:2026yxq,Maurya:2026wly,Morras:2025xfu,Planas:2025plq,Kacanja:2025kpr,Jan:2025fps}. Precession also gives the binary dynamics a particularly rich phenomenology~\cite{Gangardt:2021lic}, which includes modulations of the waveform~\cite{Apostolatos:1994mx,Kidder:1995zr}, spin-orbit resonances~\cite{Schnittman:2004vq}, distinct spin morphologies~\cite{Kesden:2014sla,Gerosa:2015tea} and instabilities~\cite{Gerosa:2015hba}. Future detectors, such as the Einstein Telescope (ET)~\cite{Punturo:2010zz,ET:2019dnz,ET:2025xjr}, Cosmic Explorer~\cite{Reitze:2019iox,Evans:2021gyd} and the Laser Interferometer Space Antenna (LISA)~\cite{LISA:2017pwj,LISA:2024hlh}, will observe longer inspirals at much higher signal-to-noise ratios (SNRs). Waveform models for eccentric precessing binaries will therefore have to be both more complete and more accurate~\cite{Purrer:2019jcp,Dhani:2024jja,LISAConsortiumWaveformWorkingGroup:2023arg}.

Waveform models for eccentric binaries with aligned spins exist in several frameworks~\cite{Gamboa:2024hli,Gamboa:2026jht,Nagar:2024dzj,Paul:2024ujx,Planas:2025feq,Ramos-Buades:2026kbq}, while inspiral-merger-ringdown models with both eccentricity and spin precession have appeared only recently~\cite{Liu:2023ldr,Gamba:2024cvy,Albanesi:2025txj,Gamboa:2026ybr}. In the post-Newtonian (PN) approach, the inspiral of an eccentric binary is described by orbit-averaged evolution equations for the orbital elements. They are obtained from a quasi-Keplerian parametrization of the conservative dynamics~\cite{Damour:1985ecc,Memmesheimer:2004cv,Klein:2010ti} and from the fluxes of energy and angular momentum~\cite{Peters:1963ux,Peters:1964zz,Arun:2007sg,Arun:2009mc,Gergely:1998sr,Gergely:1999pd,Gergely:2002fd}. Alternatively, the PN equations of motion can be integrated directly~\cite{Csizmadia:2012wy,Ireland:2019tao}. The orbit-averaged equations are known to third PN (3PN) order for nonspinning and aligned-spin binaries~\cite{Arun:2009mc,Henry:2023tka}. However, their dependence on the spin components in the orbital plane has been computed only at second PN (2PN) order~\cite{Klein:2010ti,Klein:2018ybm}.

At 2PN order, the orbit-averaged equations have predicted for more than a decade that the in-plane spins make even circular orbits eccentric~\cite{Klein:2010ti,Klein:2018ybm}. An initially circular binary becomes eccentric, and the eccentricity of precessing binaries is driven toward a residual value set by the in-plane spins (Secs.~\ref{sec:theory:summary} and~\ref{sec:Impact:ecc_evol}). This residual eccentricity has been carried over to waveform models~\cite{Klein:2021jtd,Arredondo:2024nsl,Morras:2025nlp,Morras:2026fho}, analytic phasing formulas~\cite{Bhattacharyya:2025ehc} and evolution codes~\cite{Phukon:2025yva,Fumagalli:2025asw}, and it has been interpreted as a physical effect~\cite{Phukon:2019gfh,Phukon:2025yva}. However, there are reasons to doubt the spin-induced residual eccentricity. It can make the waveform of an initially circular binary depend on its initial periastron direction, which is not well defined for circular orbits. It can also make the backward evolution of nearly circular binaries fail~\cite{Singh:2025sww}. Moreover, circular orbits around Kerr black holes, including inclined ones, have been shown to remain circular under adiabatic radiation reaction~\cite{Kennefick:1995za,Ryan:1995xi}. In this paper, we show that the spin-induced residual eccentricity is an artifact. Two effects of radiation reaction are missing when the total angular momentum radiated in GWs is converted into the evolution of the orbital elements. Both are quadratic in the spins and of 2PN order, and with them the orbit-averaged equations are complete at this order.

The first effect is a torque on the spins, and omitting it produces the residual eccentricity. With the torque, the spin-induced source of eccentricity cancels exactly, and circular orbits remain circular at this order. The torque matters because in the PN approach one computes the total angular momentum carried away by GWs, part of which is drawn from the spins rather than from the orbit. The loss of orbital angular momentum therefore follows only after subtracting the change of the spins. Refs.~\cite{Gergely:1999pd,Gergely:2002fd} made this separation, but only with the torque that the Burke--Thorne potential exerts on the rotational deformation of the bodies. The orbital average of that torque vanishes, and so does that of the radiation-reaction torque at linear order in the spins~\cite{Will:2005sn,Maia:2017gxn}. However, the spin part of the current quadrupole produces a radiation-reaction (RR) spin torque~\cite{Wang:2007ntb,Maia:2017yok} that does not average to zero and enters at the same 2PN order as the spin-spin fluxes~\cite{Kidder:1995zr,Racine:2008kj,Khalil:2023kep}. This torque, or its $\mathcal{O}(\bm{S}_1 \bm{S}_2)$ part, has been included in instantaneous evolutions of the spins~\cite{Csizmadia:2012wy,Liu:2023ldr}, but, to our knowledge, not in orbit-averaged evolutions of eccentric binaries. In the test-mass limit, the torque is accounted for implicitly, because the change of the orbit is obtained from the radiation-reaction force~\cite{Flanagan:2007tv,Sago:2015rpa}, and the angular momentum drawn from the spin of the black hole is never attributed to the orbit.

The second effect concerns the definition of the orbital elements. The spin-spin interaction makes the norm of the orbital angular momentum oscillate during each orbit, so the quasi-Keplerian elements are defined through its mean over the true anomaly~\cite{Gergely:1999pd,Klein:2010ti,Klein:2018ybm}. Radiation reaction changes the oscillation, and with it the relation between the instantaneous orbital angular momentum and its mean. This effect changes only the terms of the evolution equations that depend on the orientation of the periastron. It vanishes both for circular orbits and after averaging over a precession cycle. How these terms are shared between the torque and the change of the oscillation depends on the coordinates in which the RR force is written, and only their sum is independent of that choice.

We check the corrected equations against the limits in which the answer is known. For circular orbits, they recover the results that were derived from the energy balance alone, assuming quasi-circular orbits from the start~\cite{Kidder:1995zr,Mikoczi:2005dn,Racine:2008kj,Khalil:2023kep}. Under that assumption, the loss of orbital angular momentum follows from the energy loss.  In the test-mass limit, their precession average reproduces the evolution of the semilatus rectum and eccentricity computed in black-hole perturbation theory~\cite{Sago:2015rpa}. Their terms that depend on the orientation of the periastron agree with those of Ref.~\cite{Flanagan:2007tv}, computed for a test mass orbiting a body with a quadrupole moment.

We then test the torque with numerical relativity (NR). We include it in the \pyEFPEHM waveform model~\cite{Morras:2026fho}, in whose precession-averaged equations the second effect averages out. In three NR simulations of precessing binaries~\cite{Scheel:2025jct}, the eccentricity decays as predicted. Without the torque, \pyEFPEHM exceeds the NR eccentricity by factors of $\approx 10$--$40$ at the last common measurement.  We use the GWs of these simulations as a second test of the torque, since a circular orbit remains circular only if its energy loss equals the orbital frequency times its loss of orbital angular momentum~\cite{LeTiec:2015kgg,Buonanno:2005xu}. Given that the torque draws angular momentum from the spins, the angular momentum radiated in GWs along the orbital axis must then exceed the radiated energy divided by the orbital frequency. The fluxes themselves do not depend on the torque, but without it this imbalance would make circular orbits eccentric. We compute the imbalance from the NR waveform modes, and find that it follows the leading-order prediction of the torque, including its modulation by the precession of the spins. Once the contributions of the chirp and of the eccentricity are also subtracted from the NR imbalance, the remainder is consistent with relative 1PN corrections to the torque prediction. An imbalance that follows the prediction while the eccentricity does not grow is therefore evidence for the torque. This imbalance is closely related to the helical flux of Ref.~\cite{Khairnar:2024rzs}, carried by the radiation that does not corotate with the binary.

Finally, we quantify the impact of the torque on waveform models. Neither effect changes the evolution of the orbital frequency at fixed eccentricity. Models that assume quasi-circular orbits are therefore not affected. In models that evolve the eccentricity, omitting the torque causes a dephasing. We derive this dephasing at leading order. It scales as the squared difference of the reduced in-plane spins and inversely with the symmetric mass ratio, and it grows with the length of the inspiral. The mismatches between waveforms with and without the torque for LIGO A+~\cite{KAGRA:2013rdx}, ET and LISA scale approximately as the square of this dephasing. Their medians are of order $10^{-4}$, and they exceed $10^{-2}$ in up to $7\%$ of the binaries we consider.

Sec.~\ref{sec:theory} identifies the two missing effects, computes them and gives the corrected coefficients. Sec.~\ref{sec:Impact} studies how the torque changes the eccentricity evolution, tests it with the GW fluxes of NR simulations, and quantifies its impact on the waveform accuracy. Sec.~\ref{sec:conclusion} concludes, and Appendix~\ref{app:test_mass} details the comparisons with the test-mass limit.

\section{Corrections to the 2PN spin-spin radiation-reaction sector}
\label{sec:theory}

\subsection{Summary of existing computation and identification of missing effects}
\label{sec:theory:summary}

To describe the 2PN spin-spin radiation-reaction effects in the dynamics of compact binaries, we follow the balance-law construction of Refs.~\cite{Klein:2010ti,Klein:2018ybm}, where a conservative description of the orbit supplies the relation between its energy, angular momentum, and orbital elements, and GW losses then determine how those elements evolve. However, we show that the computation in Refs.~\cite{Klein:2010ti,Klein:2018ybm} is incomplete, missing two effects when converting the total angular-momentum loss into the evolution of the mean orbital angular momentum used by that construction. We start by introducing the ingredients needed to understand these missing effects.

We use $G=c=1$, component masses $m_i$, total mass $M=m_1+m_2$, and physical spins $\bm{S}_i$. We write the relative separation as $\bm{r} = r \uvec{n}$ and the relative velocity as $\bm{v} = \dot{\bm{r}}$, where a dot denotes a time derivative. To compute the leading quadratic-spin effects, it is sufficient to retain the Newtonian terms and the leading spin-spin corrections, which enter at 2PN. Other PN sectors are ignored in the expressions below. The local equations use instantaneous PN spin vectors, whose magnitudes are conserved at this order.

The leading spin-spin (SS) interaction energy, including spin-induced quadrupoles, is~\cite{Klein:2010ti,Gergely:2002fd}
\begin{align}
    & E_{\mathrm{SS}} = \frac{1}{r^3} \bigg\{ 3(\uvec{n} \cdot \bm{S}_1)(\uvec{n} \cdot \bm{S}_2) - \bm{S}_1 \cdot \bm{S}_2 \nonumber \\
    & + \frac{q_1 m_2}{2 m_1} \left[3(\uvec{n} \cdot \bm{S}_1)^2 - S_1^2 \right] + \frac{q_2 m_1}{2 m_2} \left[3(\uvec{n} \cdot \bm{S}_2)^2 - S_2^2 \right]\bigg\} ,
    \label{eq:standard_SS_potential}
\end{align}

\noindent where $q_i$ is the spin-induced quadrupole coefficient, with $q_i=1$ for a black hole~\cite{Poisson:1997ha}. The first line describes the mutual spin interaction and the second describes each body's quadrupole interacting with its companion's monopole. Dividing this interaction energy by the reduced mass gives the specific potential
\begin{align}
    V_{\mathrm{SS}} = \frac{E_{\mathrm{SS}}}{\nu M} =& \frac{M^3}{2 r^3} \bigg\{3(\uvec{n} \cdot \bm{s})^2 - s^2 \nonumber \\
    & + \sum_i(q_i - 1)\left[3(\uvec{n} \cdot \bm{s}_i)^2 - s_i^2 \right]\bigg\} \, ,
    \label{eq:reduced_SS_potential}
\end{align}
\noindent where we have introduced the dimensionless mass fractions and reduced spins
\begin{equation}
 \mu_i = \frac{m_i}{M}, \quad
 \nu = \mu_1\mu_2, \quad
 \bm{s}_i=\frac{\bm{S}_i}{M^2\mu_i}, \quad
 \bm{s}=\bm{s}_1 + \bm{s}_2 \, ,
 \label{eq:mass_spin_defs}
\end{equation}
\noindent with $S_i = \Vert\bm{S}_i\Vert$, $s_i = \Vert\bm{s}_i\Vert$ and $s = \Vert\bm{s}\Vert$. In the considered sector, the binding energy and orbital angular momentum are given by~\cite{Klein:2010ti,Klein:2018ybm}
\begin{subequations}
\begin{align}
 E &= \nu M \left(\frac{v^2}{2} - \frac{M}{r} + V_\mathrm{SS} \right)\, , \\
 \bm{L}&=\nu M\bm{r}\times\bm{v} \, . \label{eq:conservative_energy_angular:L}
\end{align}    
 \label{eq:conservative_energy_angular}
\end{subequations}
In the absence of radiation reaction, this system has no explicit time dependence, so the full energy $E$ is conserved. In contrast, the directional dependence of $V_\mathrm{SS}$ produces a torque, and the orbit exchanges angular momentum with the spins, making the magnitude $L = \Vert\bm{L}\Vert$ oscillate during the orbit. Following Ref.~\cite{Gergely:1999pd}, the quasi-Keplerian parametrization of Refs.~\cite{Klein:2010ti,Klein:2018ybm} is written in terms of the uniform-true-anomaly mean of $L$, which is constant over an orbit at the retained order, and is given by
\begin{equation}
 \bar{L} = \av{L}_f = \frac{1}{2\pi} \int_0^{2\pi} L(f) \, \d f \, ,
 \label{eq:Lbar_def}
\end{equation}
\noindent where $f$ is the quasi-Keplerian true anomaly, which at Newtonian order equals the azimuthal angle measured from periastron, as in Eq.~\eqref{eq:NewtonianOrbit}. At higher PN orders, periastron advance and spin-dependent harmonics modify the relation between the true anomaly and the azimuthal angle~\cite{Klein:2010ti,Klein:2018ybm}.

For easier interpretation, instead of using the energy and angular momentum, we typically identify the quasi-Keplerian orbits by their time eccentricity $e \equiv e_t$ (in the parametrization of Ref.~\cite{Klein:2010ti}) and their frequency, using the PN parameter
\begin{align}
y &= \frac{(M \omega)^{1/3}}{\sqrt{1 - e^2}} \, ,
\label{eq:y_def}
\end{align}
\noindent where $\omega = (1 + k) n$ is the mean orbital frequency, with $2\pi k$ the periastron advance per radial period, $n=2 \pi/P$ the mean motion and $P$ the radial period. At leading PN order, $y = v_\mathrm{max}/(1 + e)$, with $v_\mathrm{max}$ the maximum velocity in the orbit, reached at periastron. Therefore, $y$ is a natural velocity parameter for the PN expansion and tends to yield simpler expressions~\cite{Klein:2018ybm,Morras:2026fho}.

The energy and angular momentum of an orbit in terms of its eccentricity $e$ and PN parameter $y$ follow from the quasi-Keplerian parametrization of Refs.~\cite{Klein:2010ti,Klein:2018ybm}:
\begin{subequations}
\label{eq:conservative_element_map}
\begin{align}
    E &= - \frac{\nu M}{2}(1 - e^2)y^2 \left(1 + 2 U_0 y^4 \right) \, ,  \\
    \bar{L} &= \frac{\nu M^2}{y} \left(1 - 2 U_0 y^4 \right) \, ,
\end{align}    
\end{subequations}
\noindent where
\begin{align}
    U_0 = \frac{1}{4}\bigg[&s^2 - 3(\uvec{L}\cdot\bm{s})^2 + \sum_i(q_i - 1)\left\{s_i^2 - 3(\uvec{L}\cdot\bm{s}_i)^2\right\}\bigg] \, ,
    \label{eq:U0_definition}
\end{align}
\noindent with $\uvec{L} = \bm{L}/L$. 

During its evolution, the system emits GWs to infinity, carrying away energy and angular momentum. Denoting by $\mathcal{F}_E$ and $\bm{\mathcal{F}}_J$ the outgoing energy and angular-momentum fluxes, the conservation of total energy and angular momentum implies
\begin{subequations}
\begin{align}
 \av{\dot{E}}_\mathrm{orb}&=-\av{\mathcal{F}_E}_\mathrm{orb} \, , \\
 \av{\dot{\bm{J}}}_\mathrm{orb}&=-\av{\bm{\mathcal{F}}_J}_\mathrm{orb} \, ,
\end{align}
 \label{eq:averaged_balances}
\end{subequations}
\noindent where 
\begin{equation}
    \bm{J}=\bm{L}+\bm{S}_1+\bm{S}_2
    \label{eq:total_angular_momentum}
\end{equation}
\noindent is the total angular momentum, and $\langle \cdot \rangle_\mathrm{orb}$ is the orbital time average, i.e., 
\begin{align}
 \av{F}_\mathrm{orb}&=\frac{1}{P}\int_0^P F(t)\,\d t \, ,
 \label{eq:orb_avg_def}
\end{align}
\noindent with $P$ the radial period. At first order in radiation reaction, these averages remove the periodic near-zone (Schott) contributions to the balance equations~\cite{Wang:2007ntb,Maia:2017yok}. When the quantity being integrated is leading order in spin-spin, we hold the spin directions and $\uvec{L}$ fixed, since their rotation over an orbital period is a 1PN relative order correction, and inserting it into an already-2PN spin-spin coefficient first changes the result at 3PN~\cite{Racine:2008qv}.

To determine how these losses of energy and angular momentum change the orbital elements $Z \in \{e^2, y\}$, we invert the conservative relations and apply the chain rule. We write $\bar{\bm{L}} = \bar{L}\uvec{L}$, whose magnitude is the uniform-true-anomaly mean and whose direction is the orbital normal. The radiation-reaction part of the evolution of the orbital elements is
\begin{align}
    \left\langle \left.\dot{Z}\right|_{\mathrm{RR}} \right\rangle_{\mathrm{orb}}= & \bigg\langle \frac{\partial Z}{\partial E}\left.\dot{E}\right|_{\mathrm{RR}} + \frac{\partial Z}{\partial\bar{\bm{L}}}\cdot \left.\dot{\bar{\bm{L}}}\right|_{\mathrm{RR}} \nonumber \\
    & \qquad + \sum_i \frac{\partial Z}{\partial\bm{S}_i}\cdot \dot{\bm{S}}_{i\,\mathrm{RR}} \bigg\rangle_{\mathrm{orb}} \, .
    \label{eq:balance_chain_rule}
\end{align}
The leading-order derivative of the orbital elements with respect to the spins comes from the spin-orbit corrections and it is of order $\partial y/\partial \bm{S}_i = \ord{y^4}$ and $\partial e^2/\partial \bm{S}_i = \ord{y^3}$~\cite{Klein:2010ti,Klein:2018ybm}. The leading linear-spin radiation-reaction torque has zero orbital average~\cite{Maia:2017gxn}, and the first nonzero averaged torque, computed in Sec.~\ref{sec:theory:torques}, scales as $\av{\dot{\bm{S}}_{i\,\mathrm{RR}}}_{\mathrm{orb}} = \ord{y^{11}}$. Therefore, the associated corrections to Eq.~\eqref{eq:balance_chain_rule} are $\ord{y^{15}}$ and $\ord{y^{14}}$, that is, they are relative 3PN contributions. The derivative of the leading spin-spin corrections shown in Eq.~\eqref{eq:conservative_element_map} adds another power of $y$, giving a relative 3.5PN contribution cubic in spin.

Corrections to Eq.~\eqref{eq:balance_chain_rule} related to the direction of the orbital angular momentum $\uvec{L}$ are also beyond the required order. The spin-independent radiation-reaction force is planar and does not change $\uvec{L}$. The leading force that changes $\uvec{L}$ is the spin-orbit term that scales as $\dot{\uvec{L}}|_{\mathrm{RR}} = \ord{y^{11}}$~\cite{Maia:2017gxn}. Meanwhile, the leading-order derivatives of the orbital elements with respect to $\uvec{L}$ come again from spin-orbit corrections and scale as $\partial y/\partial\uvec{L} = \ord{y^4}$ and $\partial e^2/\partial\uvec{L} = \ord{y^3}$, and their product with $\dot{\uvec{L}}|_{\mathrm{RR}}$ also starts contributing at relative 3PN to Eq.~\eqref{eq:balance_chain_rule}.

Therefore, at the order considered, Eq.~\eqref{eq:balance_chain_rule} reduces to
\begin{align}
    \left\langle \left.\dot{Z}\right|_{\mathrm{RR}} \right\rangle_{\mathrm{orb}}
    = {} & \frac{\partial Z}{\partial E}\av{\dot{E}}_{\mathrm{orb}}
    + \frac{\partial Z}{\partial\bar{L}}
    \left\langle \left.\dot{\bar{L}}\right|_{\mathrm{RR}} \right\rangle_{\mathrm{orb}} \, .
    \label{eq:balance_chain_rule_2PN}
\end{align}

The calculation in Refs.~\cite{Klein:2010ti,Klein:2018ybm,Gergely:1999pd,Gergely:2002fd} already includes the explicit spin-spin contributions to the GW fluxes, as well as the changes in their orbital averages caused by the spin-spin modification of the conservative orbit. However, Refs.~\cite{Klein:2010ti,Klein:2018ybm,Gergely:1999pd,Gergely:2002fd} missed two effects that arise when relating the angular momentum carried away by GWs to the change of $\bar{L}$. For the first effect, we note that the flux determines the loss of the total angular momentum $\bm{J}$, whereas the orbital elements depend on the mean orbital magnitude $\bar{L}$. The orbital loss must therefore be separated from the spin loss. Differentiating $L = \Vert\bm{L}\Vert$ and using $\bm{J} = \bm{L} + \bm{S}_1 + \bm{S}_2$ gives
\begin{equation}
    \dot{L} = \uvec{L} \cdot \dot{\bm{L}} = \uvec{L} \cdot \dot{\bm{J}} - \uvec{L} \cdot \left(\dot{\bm{S}}_1 + \dot{\bm{S}}_2\right) \, .
    \label{eq:dLdt_from_dJdt}
\end{equation}
This separation was already made in Refs.~\cite{Gergely:1999pd,Gergely:2002fd}, but with a torque whose orbital average vanishes. However, as shown in Sec.~\ref{sec:theory:torques}, the spin part of the current quadrupole produces a radiation-reaction torque that does not average to zero, and that must be subtracted from the total loss to obtain the correct $\dot{L}$ at the order considered. The second effect, missed in Refs.~\cite{Klein:2010ti,Klein:2018ybm,Gergely:1999pd,Gergely:2002fd} and computed in Sec.~\ref{sec:theory:meanL}, is the change due to radiation reaction in the relation between the instantaneous $L$ and the $\bar{L}$ on which the orbital elements depend. Writing the difference between $L$ and $\bar{L}$ as
\begin{equation}
    \Delta L = L - \bar{L}  \, ,
    \label{eq:DeltaL_def}
\end{equation}
\noindent with $\av{\Delta L}_f = 0$, and denoting additions to the existing computation of Refs.~\cite{Klein:2010ti,Klein:2018ybm} with a $\delta$, the two missing contributions are then
\begin{align}
    \delta \av{\dot{\bar{L}}}_{\mathrm{orb}} = {} & - \av{\uvec{L} \cdot (\dot{\bm{S}}_{1\,\mathrm{RR}} + \dot{\bm{S}}_{2\,\mathrm{RR}})}_{\mathrm{orb}} \nonumber\\
    &- \left\langle \left.\frac{\d\Delta L}{\d t}\right|_{\mathrm{orb\,RR}} \right\rangle_{\mathrm{orb}} \, ,
    \label{eq:two_corrections}
\end{align}
\noindent where the subscript ``$\mathrm{orb\,RR}$'' means the change caused by the orbital reaction force. Because $\Delta L$ is already a 2PN spin-spin correction, only the leading, spin-independent radiation-reaction force will be needed for this term.

Both corrections to the existing computation enter only through the angular-momentum term in Eq.~\eqref{eq:balance_chain_rule_2PN}. There is no analogous correction to the averaged energy loss, since the work of the reaction spin torques through the spin-dependent binding energy enters beyond relative 2PN~\cite{Wang:2007ntb,Maia:2017yok}, and the conserved binding energy already includes $E_{\mathrm{SS}}$, so there is no conservative oscillation of the energy.

Using Eq.~\eqref{eq:conservative_element_map} together with Eq.~\eqref{eq:balance_chain_rule_2PN} gives the response to an additional loss,
\begin{subequations}
\label{eq:dDyDe_of_dEL}
\begin{align}
    \delta \D y &= - \frac{y^2}{M^2 \nu} \delta \D \bar{L} \, , \\
    \delta \D e^2 &= \frac{2}{M \nu y^2} \delta \D E - \frac{2(1 - e^2)y}{M^2 \nu} \delta \D \bar{L} \, ,
\end{align}
\end{subequations}
\noindent where 
\begin{equation}
    \D = \frac{M}{(1 - e^2)^{3/2}} \frac{\d}{\d t} \, .
    \label{eq:D_def}
\end{equation}

The inspiral is described by $y$, $e$, the mean orbital phase $\lambda$, and the periastron-advance phase $\delta\lambda$~\cite{Klein:2018ybm}:
\begin{subequations}
\label{eq:RR_eqs_no_SP}
\begin{align}
 \D y &= \nu y^9 \sum_{n \geq 0} a_n \left(y, e^2, \uvec{L}, \bm{s}_1, \bm{s}_2 \right) y^n \, , \\
 \D e^2 &= - \nu y^8 \sum_{n \geq 0} b_n \left(y, e^2, \uvec{L}, \bm{s}_1, \bm{s}_2 \right) y^n \, , \\
 \D \lambda &= y^3 \, , \\
 \D \delta\lambda &= \frac{k y^3}{1 + k}, \quad k = y^2 \sum_{n \geq 0} k_n\left(y, e^2, \uvec{L}, \bm{s}_1, \bm{s}_2 \right) y^n  \label{eq:RR_eqs_no_SP:dl}\, .
\end{align}
\end{subequations}
In this work we focus on the leading spin-spin coefficients, $a_4^{\mathrm{SS}}$ and $b_4^{\mathrm{SS}}$. In them, we expect all quadratic-in-spin terms allowed by the symmetries of the problem to appear. For compact expressions, we use
\begin{align}
    &\sigma(A, B, C, D(q), E(q), F(q)) \nonumber \\*
    &= A s^2 + B(\uvec{L} \cdot \bm{s})^2
    + C \Vert\bm{s}_{\perp}\Vert^2 \cos{2\psi} \nonumber \\*
    &+ \sum_{i=1}^2 \bigg[D(q_i)s_i^2
    + E(q_i)(\uvec{L} \cdot \bm{s}_i)^2 + F(q_i)\Vert\bm{s}_{i\perp}\Vert^2 \cos{2\psi_i}\bigg] ,
    \label{eq:sigma_definition}
\end{align}
where
\begin{equation}
    \bm{s}_{i\perp} = \bm{s}_i - (\uvec{L} \cdot \bm{s}_i)\uvec{L},
    \qquad \bm{s}_{\perp} = \bm{s}_{1\perp} + \bm{s}_{2\perp} \, .
    \label{eq:s_iperp}
\end{equation}
The angles $\psi$ and $\psi_i$ are measured from the periastron line to the in-plane projections of $\bm{s}$ and $\bm{s}_i$. The last three arguments of $\sigma$ are evaluated at $q = q_i$ inside the sum.

The existing computation of Refs.~\cite{Klein:2010ti,Klein:2018ybm} yields the following leading spin-spin coefficients, which we denote with a tilde:
\begin{widetext}
\begin{subequations}
    \label{eq:ab4SS_full_Klein}
    \begin{align}
\tilde{a}_4^\mathrm{SS} = &
    \sigma \bigg( - \frac{84}{5} - \frac{228}{5} e^2 - \frac{33}{5} e^4, \frac{242}{5} 
	+ \frac{654}{5} e^2 + \frac{381}{20} e^4, - \frac{447}{10} e^2 - \frac{93}{10} e^4, \frac{88}{5} - 16 q + \left(48 - \frac{216}{5} q \right) e^2 + \left( \frac{69}{10} - \frac{63}{10} q \right) e^4, \nonumber\\
	&  - \frac{244}{5} + 48 q + \left(-132 + \frac{648}{5} q \right) 
	e^2 + \left(- \frac{96}{5} + \frac{189}{10} q \right) e^4, \left(1 - q\right) \left( \frac{447}{10} e^2 + \frac{93}{10} e^4 \right) \bigg) \, , \\
\tilde{b}_4^\mathrm{SS} = &
    \sigma \bigg( \frac{2}{3} 
	-\frac{1961}{15} e^2 - \frac{2527}{12}e^4 - \frac{157}{8} e^6, - \frac{2}{3} + 
	\frac{5623}{15} e^2 + \frac{2393}{4} e^4 + \frac{447}{8} e^6, -\frac{5527}{30} e^2 - 
	\frac{10117}{30} e^4 - \frac{5507}{160} e^6, \nonumber\\
	& -\frac{4}{3} + \left( \frac{682}{5} - \frac{1876}{15} q \right) 
	e^2 + \left(\frac{1337}{6} - \frac{595}{3} q \right) e^4 + \left( \frac{83}{4} - 
	\frac{37}{2} q \right) e^6,	\frac{4}{3} + \left( - \frac{5618}{15} + \frac{1876}{5} q 
	\right) e^2 \nonumber\\
	&+ \left(- \frac{1203}{2} + 595 q \right) e^4 + \left( - \frac{225}{4} + \frac{111}{2} q 
	\right) e^6 , \left( \frac{2764}{15} - \frac{921}{5} q \right) e^2 + \left(\frac{1687}{5} - 
	\frac{5056}{15} q \right) e^4 + \left( \frac{551}{16} - \frac{172}{5} q \right) e^6 \bigg)  \, , \label{eq:ab4SS_full_Klein:b4}
    \end{align}
\end{subequations}
\end{widetext}
\noindent where the coefficient $111 q/4$ of the $e^6$ term in the fifth argument of $\sigma$ in $\tilde{b}_4^{\mathrm{SS}}$, as printed in Ref.~\cite{Klein:2018ybm}, has been corrected to $111 q/2$~\cite{Morras:2025nlp,Phukon:2025yva}. Using that
\begin{equation}
    \left\Vert\bm{s}_{1\perp} - \bm{s}_{2\perp}\right\Vert^2 = \sigma(-1, 1, 0, 2, -2, 0) \, ,
    \label{eq:transverse_spin_difference}
\end{equation}
\noindent we can see that at $e = 0$, Eq.~\eqref{eq:ab4SS_full_Klein:b4} gives $\tilde{b}_4^{\mathrm{SS}} = -2\Vert\bm{s}_{1\perp} - \bm{s}_{2\perp}\Vert^2/3$. Together with the leading $b_0 = (608 e^2 + 242 e^4)/15$, this predicts that $e^2$ grows whenever it is below~\cite{Klein:2010ti,Klein:2018ybm}
\begin{equation}
    e_{\mathrm{min,Klein}}^2 = \frac{5y^4}{304} \left\Vert\bm{s}_{1\perp} - \bm{s}_{2\perp}\right\Vert^2 \, .
    \label{eq:emin}
\end{equation}
We will see that the radiation-reaction spin torque correction removes this spurious minimum eccentricity.

\subsection{Radiation-reaction spin torques}
\label{sec:theory:torques}

The first correction considered concerns how the angular-momentum loss is shared between the orbit and the spins. Refs.~\cite{Gergely:1999pd,Gergely:2000jz,Gergely:2002fd}, building on Refs.~\cite{Gergely:1998at,Gergely:1998sr}, included the torque exerted by the Burke--Thorne field on each body's rotational deformation, and found that its orbital average vanishes. However, the gravitomagnetic reaction field~\cite{Blanchet:1996vx} also acts on the spins. Its spin-dependent part, sourced by the spin contribution to the current quadrupole, gives a torque~\cite{Maia:2017yok} with a nonzero orbital average, which changes the orbital loss at the same relative 2PN order as the spin-spin flux~\cite{Kidder:1995zr,Racine:2008kj,Khalil:2023kep}.

The mutual-spin torque was computed in Ref.~\cite{Wang:2007ntb}, and the complete quadratic-spin torque, including self-spin and finite-size terms, in Ref.~\cite{Maia:2017yok}. We use the instantaneous spins and Burke--Thorne reaction coordinates of Refs.~\cite{Maia:2017gxn,Maia:2017yok} for both this torque and the orbital force in Sec.~\ref{sec:theory:meanL}.

To understand the origin of the radiation-reaction spin torques, it is useful to write the relevant source multipoles~\cite{Maia:2017yok}:
\begin{subequations}
\label{eq:reaction_multipoles}
\begin{align}
    I_{\mathrm{N}}^{ab} &= \nu M r^{\langle a}r^{b\rangle} \, , \\
    J_{\mathrm{S}}^{ab} &= \frac{3}{2}r^{\langle a} \left(\mu_2 S_1^{b\rangle} - \mu_1 S_2^{b\rangle}\right) \, , \label{eq:reaction_multipoles:JS} \\
    I_{\mathrm{Q}}^{ab} &= -\sum_i\frac{q_i}{m_i}S_i^{\langle a}S_i^{b\rangle} \, .
\end{align}
\end{subequations}
Here angle brackets on tensor indices denote the symmetric trace-free part. The moments describe, respectively, the orbital mass quadrupole, the spin part of the current quadrupole, and the intrinsic spin-induced mass quadrupoles. In terms of these moments, the local torque on body 1 is
\begin{align}
    \dot{\bm{S}}_{1\,\mathrm{RR}} = {} &
    \frac{8\mu_2}{15}\left(\frac{\d^5 J_{\mathrm{S}}}{\d t^5}\bm{r}\right)\times\bm{S}_1 - \frac{2q_1}{5m_1}\left(\frac{\d^5 I_{\mathrm{N}}}{\d t^5} \bm{S}_1\right)\times\bm{S}_1 \, ,
    \label{eq:spin_torque_multipoles}
\end{align}
\noindent where tensor-vector multiplication contracts the second tensor index. The first term is the action of the spin-current radiation-reaction field on the spin. Since $J_{\mathrm{S}}^{ab}$ contains both spins, it produces both mutual and self-spin terms. The second term is the torque exerted by the leading-order radiation-reaction field on the spin-induced quadrupole of body 1. 

Taking the derivatives along Newtonian motion ($\ddot{\bm{r}} = -M\bm{r}/r^3$) with the spins fixed gives~\cite{Maia:2017yok}\footnote{The term proportional to $C_{ES^{2}}^{(1)} \equiv q_1$ in Eqs.~(3.15) and~(3.16) of Ref.~\cite{Maia:2017yok} has the opposite overall sign. The correct sign can be obtained from the coupling $H = \frac{1}{5} \frac{\d^5 I_{\mathrm{N}}^{ab}}{{\d t}^5} I_{\mathrm{Q}}^{ab}$ and $\dot{\bm{S}}_i = (\partial H/\partial\bm{S}_i)\times\bm{S}_i$. In Eq.~\eqref{eq:dS1RR_raw} we have corrected this sign.}
\begin{widetext}    
\begin{align}
{\dot{{\bm{S}}}}_{1\, \rm RR} = {} &\frac{2M\nu}{15r^{6}} \bigg\{  6r^{2}\dot{r}\left(  {{\bm{S}}}_{1}\times{{\bm{S}}}_{2}\right)  \left( 11\frac{M}{r}-18v^{2}+30\dot{r}^{2}\right)    - 3r\left(  {{\bm{S}}}_{1}\times{{\bm{v}}}\right)  \left( \left(  {{\bm{S}}}_{2}\cdot{{\bm{r}}}\right)  -\frac{m_{2}}{m_{1}}\left(  {{\bm{S}}}_{1}\cdot{{\bm{r}}}\right)  \right) \left(  8\frac{M}{r}-9v^{2}+45\dot{r}^{2}\right)  \nonumber \\
	& \qquad +\left(  {{\bm{S}}}_{1}\times{{\bm{r}}}\right)  \bigg[ 15\dot{r}\left(  \left(  \bm{S}_{2}\cdot{{\bm{r}}}\right)  -\frac{m_{2}}{m_{1}}\left(  {{\bm{S}}}_{1}\cdot{{\bm{r}}}\right)  \right) \left(  2\frac{M}{r}-3v^{2}+7\dot{r}^{2}\right)   \nonumber \\
	& \qquad \qquad \qquad\quad  +   2r\left(  \left(  {{\bm{S}}}_{2}\cdot {{\bm{v}}}\right)  -\frac{m_{2}}{m_{1}}\left(  {{\bm{S}}}_{1}\cdot{{\bm{v}}}\right)  \right)  \left(  8\frac{M}{r} - 9v^{2}+45\dot{r}^{2}\right)  \bigg]  \bigg\}   \nonumber \\
	&   + \frac{4 q_1 m_{2}}{5r^{5}} \bigg\{  4\left(  \frac{M}{r} - 3v^{2}+15\dot{r}^{2}\right)  \left[  \left(  {\bm{r}}\times{\bm{S}}_{1}\right)  \left(  {\bm{S}}_{1}\cdot{\bm{v}}\right)  +\left( {\bm{v}}\times{\bm{S}}_{1}\right)  \left(  {\bm{S}}_{1}\cdot {\bm{r}}\right)  \right]   \nonumber \\
	&  \qquad\qquad\qquad +15\frac{\dot{r}}{r}\left(  {\bm{r}}\times{\bm{S}}_{1}\right) \left(  {\bm{S}}_{1}\cdot{\bm{r}}\right)  \left(  3v^{2}-7\dot{r}^{2}\right)  -30r\dot{r}\left(  {\bm{v}}\times{\bm{S}}_{1}\right)  \left( {\bm{S}}_{1}\cdot{\bm{v}}\right)  \bigg\}  \, ,
\label{eq:dS1RR_raw}
\end{align}
\end{widetext}
\noindent and the torque on body 2 follows by exchanging $1 \leftrightarrow 2$. To compute the leading correction to the orbital evolution, we average Eq.~\eqref{eq:dS1RR_raw} over a Newtonian orbit, described by the Keplerian parametrization~\cite{Damour:1985ecc,Colwell:1993book}
\begin{subequations}
\label{eq:NewtonianOrbit}
\begin{align}
    r(u) & = a (1 - e \cos{u}) \, ,\label{eq:NewtonianOrbit:r} \\
    \phi_\mathrm{N}(u) & = f \equiv 2 \arctan\left[\left(\frac{1+e}{1-e}\right)^{1/2} \tan{\frac{u}{2}}\right] \, , \label{eq:NewtonianOrbit:v} \\
    \ell(u) & \equiv n (t - t_0) = u - e \sin{u} \, , \label{eq:NewtonianOrbit:l}
\end{align}
\end{subequations}
\noindent where $0\leq e<1$, $\phi_\mathrm{N}$ is the Newtonian orbital phase measured from periastron, $t_0$ is a constant of integration, and $u$, $f$, and $\ell$ are the eccentric, true, and mean anomalies. At Newtonian order, the semi-major axis and mean motion are
\begin{subequations}
\label{eq:an_of_ye}
\begin{align}
    a &= \frac{M}{(1 - e^2)y^2} \, , \\*
    n &= \frac{(1 - e^2)^{3/2}y^3}{M} \, .
\end{align}
\end{subequations}
For a periodic function $F$, the time average in Eq.~\eqref{eq:orb_avg_def} can then be written as
\begin{align}
    \av{F}_{\mathrm{orb}}
    &= \frac{1}{P}\int_t^{t+P} F(t')\,\d t'
    = \frac{1}{2\pi}\int_{-\pi}^{\pi}F(\ell)\,\d\ell \nonumber \\
    &= \frac{1}{2\pi}\int_{-\pi}^{\pi}(1 - e\cos u)F(u)\,\d u \nonumber \\ 
    &= \frac{(1 - e^2)^{3/2}}{2\pi} \int_0^{2\pi}\frac{F(f)}{(1 + e\cos f)^2}\,\d f \, .
    \label{eq:orb_avg_anomalies}
\end{align}
Applying this orbit average to Eq.~\eqref{eq:dS1RR_raw}, we obtain
\begin{equation}
    \left\langle \D \bm{S}_{1\, \rm RR} \right \rangle_\mathrm{orb} \!\! =\! M^2 \nu^2 y^{11} \! \left(\! \frac{1}{3} \! + \! e^2 \! + \! \frac{e^4}{8} \! \right) \bm{s}_1 \times \left[(\bm{s}_1 - \bm{s}_2) \! \times \! \uvec{L} \right] \! ,
    \label{eq:dS1RR_avg}
\end{equation}
\noindent and again the torque on body 2 follows from exchanging the labels $1 \leftrightarrow 2$. These torques can be used to compute the first term in Eq.~\eqref{eq:two_corrections}, yielding
\begin{align}
    (\delta\D\bar{L})_{\mathrm{RRST}} &= - \av{\uvec{L} \cdot \left(\D\bm{S}_{1\, \rm RR} + \D\bm{S}_{2\, \rm RR} \right)}_\mathrm{orb} \nonumber \\*
    &= M^2\nu^2 y^{11}\left(\frac{1}{3} + e^2 + \frac{e^4}{8}\right) \left\Vert\bm{s}_{1\perp} - \bm{s}_{2\perp}\right\Vert^2 \, .
    \label{eq:dDL}
\end{align}
Although the radiation-reaction spin torques preserve the spin magnitudes, they decrease the projection of the total spin along $\uvec{L}$. Subtracting this loss leaves a smaller orbital loss than one would infer by assigning the entire flux to the orbit. Applying Eq.~\eqref{eq:dDyDe_of_dEL} with $(\delta\D E)_{\mathrm{RRST}} = 0$ gives
\begin{subequations}
\label{eq:dDyDe_of_ye_RRST}
\begin{align}
    (\delta\D y)_{\mathrm{RRST}}   =& -\nu y^{13}\left(\frac{1}{3} + e^2 + \frac{e^4}{8}\right) \left\Vert\bm{s}_{1\perp} - \bm{s}_{2\perp}\right\Vert^2 \, , \\
    (\delta\D e^2)_{\mathrm{RRST}} =& -2\nu y^{12}(1 - e^2)\left(\frac{1}{3} + e^2 + \frac{e^4}{8}\right)
    \nonumber \\
    & \times \left\Vert\bm{s}_{1\perp} - \bm{s}_{2\perp}\right\Vert^2 \, .
\end{align}
\end{subequations}
At $e = 0$, this cancels the source $2\nu y^{12}\Vert\bm{s}_{1\perp} - \bm{s}_{2\perp}\Vert^2/3$ of spin-induced eccentricity in the existing computation of Refs.~\cite{Klein:2010ti,Klein:2018ybm}. Eq.~\eqref{eq:dDyDe_of_ye_RRST} gives the coefficient corrections
\begin{subequations}
\label{eq:da4b4_RRST}
\begin{align}
    (\delta a_4^{\mathrm{SS}})_{\mathrm{RRST}}   =& -\left(\frac{1}{3} + e^2 + \frac{e^4}{8}\right) \sigma(-1,1,0,2,-2,0) \, , \\
    (\delta b_4^{\mathrm{SS}})_{\mathrm{RRST}} =& -2 (1-e^2) (\delta a_4^{\mathrm{SS}})_{\mathrm{RRST}} \, .
\end{align}
\end{subequations}

\subsection{Effect of radiation reaction on the orbital angular-momentum oscillation}
\label{sec:theory:meanL}

The second correction arises because the orbital radiation-reaction force changes the oscillation of $L$ around $\bar{L}$ as the binary inspirals. We first compute $\Delta L$ from the spin-spin potential, and then determine how the reaction force changes it.

To compute the conservative oscillation, we follow the force and torque directly. The leading spin-spin potential in Eq.~\eqref{eq:reduced_SS_potential} is independent of velocity, so its contribution to the acceleration is
\begin{equation}
    \bm{a}_{\mathrm{SS}} = -\frac{\partial V_{\mathrm{SS}}}{\partial\bm{r}} \, .
    \label{eq:SS_acceleration}
\end{equation}
Differentiating $L = \Vert\bm{L}\Vert = \nu M \Vert\bm{r}\times\bm{v}\Vert$, we find that
\begin{equation}
    \dot{L}_\mathrm{SS} = \uvec{L} \cdot \dot{\bm{L}} = \nu M \uvec{L} \cdot (\bm{r} \times \bm{a}_\mathrm{SS}) = -\nu M \uvec{L} \cdot \left(\bm{r} \times \frac{\partial V_\mathrm{SS}}{\partial \bm{r}}\right)  \, .
    \label{eq:SS_scalar_torque}
\end{equation}
Since this torque is already a leading 2PN spin-spin contribution, Newtonian orbital relations suffice when evaluating it. We choose the $x$ axis along periastron and the $z$ axis along the leading orbital normal $\uvec{L}$, and hold the spin directions fixed. In terms of the true anomaly, the Keplerian orbits can then be written as
\begin{subequations}
\label{eq:true_anomaly_Kepler}
\begin{align}
    \bm{r} &= \frac{M}{y^2}\frac{1}{1 + e\cos f}(\cos{f},\sin{f},0) \, , \\*
    \bm{v} &= y (-\sin{f},e + \cos{f},0) \, , \\*
    \frac{\d t}{\d f} &= \frac{M}{y^3}\frac{1}{(1 + e\cos{f})^2} \, ,
\end{align}    
\end{subequations}
\noindent with the spins given by
\begin{align}
\bm{s}_i = (\Vert\bm{s}_{i\perp}\Vert\cos{\psi_i}, \Vert\bm{s}_{i\perp}\Vert\sin{\psi_i}, \bm{s}_{i} \cdot \uvec{L}) \, . 
\end{align}

Multiplying Eq.~\eqref{eq:SS_scalar_torque} by $\d t/{\d f}$ and substituting the potential of Eq.~\eqref{eq:reduced_SS_potential} and the Keplerian relations of Eq.~\eqref{eq:true_anomaly_Kepler}, we obtain
\begin{align}
    \frac{\d L}{\d f}
    =& -\nu M \frac{\d t}{\d f} \uvec{L} \cdot \left(\bm{r} \times \frac{\partial V_\mathrm{SS}}{\partial \bm{r}}\right) \nonumber\\
    =& \frac{3}{2} \nu M^2 y^3 (1 + e\cos f) \bigg\{\Vert\bm{s}_{\perp}\Vert^2\sin\bigl[2(f - \psi)\bigr]
    \nonumber \\
    &\qquad + \sum_i(q_i - 1)\Vert\bm{s}_{i\perp}\Vert^2
    \sin\bigl[2(f - \psi_i)\bigr]\bigg\} \, .
    \label{eq:L_conservative_ode}
\end{align}
To obtain $\Delta L = L(f) - \bar{L}$, we integrate Eq.~\eqref{eq:L_conservative_ode} and impose $\av{\Delta L}_f = 0$, obtaining
\begin{align}
    \Delta L = - \frac{3}{4} \nu M^2 y^3 \bigg[&
    U_c\left(\cos 2f + e\cos f + \frac{e}{3}\cos 3f\right)
    \nonumber \\
    &+ U_s\left(\sin 2f + e\sin f + \frac{e}{3}\sin 3f\right)\bigg] \, ,
    \label{eq:Lprimitive}
\end{align}
\noindent where the two coefficients collect the spin projections relative to periastron:
\begin{subequations}
\label{eq:UcUs}
\begin{align}
    U_c &= \Vert\bm{s}_{\perp}\Vert^2\cos 2\psi + \sum_i(q_i - 1)\Vert\bm{s}_{i\perp}\Vert^2\cos 2\psi_i \nonumber\\
    &= \sigma(0,0,1,0,0,q-1)\, ,  \label{eq:UcUs:Uc} \\
    U_s &= \Vert\bm{s}_{\perp}\Vert^2\sin 2\psi + \sum_i(q_i - 1)\Vert\bm{s}_{i\perp}\Vert^2\sin 2\psi_i \, .
\end{align}    
\end{subequations}
This oscillation comes from a reversible exchange, where the spins gain the angular momentum lost by the orbit, while keeping the spin magnitudes fixed. The spin Poisson bracket $\dot{\bm{S}}_i|_{\mathrm{SS}} = (\partial E_{\mathrm{SS}}/\partial\bm{S}_i)\times\bm{S}_i$ gives the opposite longitudinal torque~\cite{Racine:2008qv,Maia:2017yok}, so that the oscillating part $\delta\bm{S}_\mathrm{SS}$ of the total spin satisfies $\uvec{L}\cdot\delta\bm{S}_\mathrm{SS} = -\Delta L$. The change of this spin oscillation under radiation reaction is therefore already contained in the change of $\Delta L$ computed below, and must not be added again.

To compute the radiation-reaction effect on a given function $F(\bm{r}, \bm{v}, \bm{S}_i)$, we use that the chain rule reads
\begin{align}
    \dot{F} = {} & \frac{\partial F}{\partial\bm{r}}\cdot\bm{v} + \frac{\partial F}{\partial\bm{v}}\cdot(\bm{a}_{\mathrm{cons}} + \bm{a}_{\mathrm{RR}}) + \sum_i\frac{\partial F}{\partial\bm{S}_i}\cdot\dot{\bm{S}}_i \, .
    \label{eq:full_state_derivative}
\end{align}
The contribution of the orbital radiation-reaction force is the term
\begin{equation}
    \left.\dot{F}\right|_{\mathrm{orb\,RR}} = \left.\frac{\partial F}{\partial\bm{v}}\right|_{\bm{r},\bm{S}_i}\cdot\bm{a}_{\mathrm{RR}} \, ,
    \label{eq:orbital_RR_derivative}
\end{equation}
\noindent where the position and spins are held fixed in the partial derivative. The leading-order radiation-reaction acceleration, in the Burke--Thorne coordinates used for the radiation-reaction spin torques, is given by~\cite{Blanchet:1996vx,Maia:2017gxn}
\begin{equation}
    a_\mathrm{RR}^a =  -\frac{2}{5}\frac{\d^5 I_{\mathrm{N}}^{ab}}{\d t^5} r^b \, .
    \label{eq:aRR_LO_of_IN}
\end{equation}
Evaluating the derivatives of the mass quadrupole in Eq.~\eqref{eq:reaction_multipoles} along Newtonian motion ($\ddot{\bm{r}} = -M\bm{r}/r^3$) gives
\begin{align}
    \bm{a}_{\mathrm{RR}} = \frac{8\nu M^2}{5r^3}\bigg\{&
    \frac{(\bm{r}\cdot\bm{v})}{r^2}
    \left[18v^2 - \frac{25(\bm{r}\cdot\bm{v})^2}{r^2} + \frac{2M}{3r}\right]\bm{r}
    \nonumber \\
    &- \left[6v^2 - \frac{15(\bm{r}\cdot\bm{v})^2}{r^2} - \frac{2M}{r}\right]\bm{v}\bigg\} \, .
    \label{eq:BTforce}
\end{align}
In order to compute the change in $\Delta L$ due to radiation reaction using Eq.~\eqref{eq:orbital_RR_derivative}, we express $\Delta L$ as a function of the instantaneous position, velocity, and spins using Newtonian relations. To do this, we use the eccentricity vector,
\begin{align}
    \bm{e} &= \frac{\bm{v}\times(\bm{r}\times\bm{v})}{M} - \frac{\bm{r}}{r}
    \nonumber \\
    &= \frac{1}{M}\left[\left(v^2 - \frac{M}{r}\right)\bm{r}- (\bm{r}\cdot\bm{v})\bm{v}\right] \, ,
    \label{eq:local_eccentricity_vector}
\end{align}
\noindent which is conserved at Newtonian order, points toward periastron, and has magnitude equal to the eccentricity, i.e.,
\begin{equation}
    e = \Vert\bm{e}\Vert = \sqrt{1 + \frac{j^2}{M^2}\left(v^2 - \frac{2M}{r}\right)} \, ,
    \label{eq:local_eccentricity_magnitude}
\end{equation}
\noindent where
\begin{equation}
    j = \Vert\bm{r}\times\bm{v}\Vert = \frac{M}{y}
    \label{eq:specific_angular_momentum}
\end{equation}
\noindent is the specific Newtonian orbital angular momentum, and the second equality holds only at Newtonian order. From Eq.~\eqref{eq:true_anomaly_Kepler}, we can then see that the cosine and sine of the true anomaly can be written as
\begin{align}
    \cos{f} &= \frac{\bm{e}\cdot\bm{r}}{er} = \frac{1}{e}\left(\frac{j^2}{Mr} - 1\right) \, , \nonumber \\
    \sin{f} &= \frac{(\uvec{L}\times\bm{e})\cdot\bm{r}}{er} = \frac{j(\bm{r}\cdot\bm{v})}{Mer} \, .
    \label{eq:local_anomaly_identities}
\end{align}
Finally, using that the spin angles $\psi_i$ are measured from the same periastron direction, the two components of the projected spin in this basis are
\begingroup\allowdisplaybreaks[0]\postdisplaypenalty=10000
\begin{align}
    \Vert\bm{s}_{i\perp}\Vert\cos\psi_i &= \frac{\bm{s}_i\cdot\bm{e}}{e} \, , \nonumber \\
    \Vert\bm{s}_{i\perp}\Vert\sin\psi_i &= \frac{(\uvec{L}\times\bm{e})\cdot \bm{s}_i}{e} \, .
    \label{eq:local_spin_projections}
\end{align}
\endgroup

The relations above provide every substitution needed in Eq.~\eqref{eq:Lprimitive}. We expand its double and triple harmonics in terms of $\cos{f}$ and $\sin{f}$, and simplify using $j^2 = r^2v^2 - (\bm{r}\cdot\bm{v})^2$. Although the individual angular substitutions are undefined at $e = 0$, their inverse powers of $e$ cancel in the complete expression. The resulting expression has a regular circular limit and reads
\begin{widetext}
\begin{align}
    \Delta L = -\frac{\nu M^5}{4j^5}\bigg\{&\left[\frac{4j^4}{Mr^3} - v^2 + \frac{2(\bm{r}\cdot\bm{v})^2}{r^2}\right] \left[(\bm{r}\cdot\bm{s})^2 + \sum_i(q_i - 1)(\bm{r}\cdot\bm{s}_i)^2\right] + \left[r^2 - \frac{4rj^2}{M}\right] \left[(\bm{v}\cdot\bm{s})^2 + \sum_i(q_i - 1)(\bm{v}\cdot\bm{s}_i)^2\right] \nonumber \\
    &+ \left[\frac{4j^2}{Mr} - 2\right](\bm{r}\cdot\bm{v}) \left[(\bm{r}\cdot\bm{s})(\bm{v}\cdot\bm{s}) + \sum_i(q_i - 1)(\bm{r}\cdot\bm{s}_i)(\bm{v}\cdot\bm{s}_i)\right]\bigg\} \, .
    \label{eq:Llocal}
\end{align}
\end{widetext}

Using Eq.~\eqref{eq:Llocal}, it is straightforward to compute the contribution of the orbital radiation-reaction force to ${\d \Delta L}/{\d t}$ using Eq.~\eqref{eq:orbital_RR_derivative}. We take the partial derivative of Eq.~\eqref{eq:Llocal} with respect to $\bm{v}$, compute the scalar product of the resulting expression with the leading-order acceleration $\bm{a}_{\mathrm{RR}}$ of Eq.~\eqref{eq:aRR_LO_of_IN}, and substitute the Keplerian orbit of Eq.~\eqref{eq:true_anomaly_Kepler}. Performing the orbital average of the resulting expression with Eq.~\eqref{eq:orb_avg_anomalies} gives
\begin{align}
    &\left\langle \left.\frac{\d \Delta L}{\d t}\right|_{\mathrm{orb\,RR}} \right\rangle_{\mathrm{orb}} = \nonumber\\*
    & \qquad -M \nu^2 y^{11} (1 - e^2)^{3/2} e^2\left(\frac{659}{30} + \frac{16}{5}e^2\right) \nonumber \\*
    &\qquad\times\bigg[\Vert\bm{s}_{\perp}\Vert^2\cos 2\psi + \sum_i(q_i - 1)\Vert\bm{s}_{i\perp}\Vert^2\cos 2\psi_i\bigg] \, .
    \label{eq:Lmean_integral}
\end{align}

Rescaling the time derivative with Eq.~\eqref{eq:D_def} and using $U_c$ from Eq.~\eqref{eq:UcUs:Uc}, the second contribution in Eq.~\eqref{eq:two_corrections} is then
\begin{align}
    & (\delta\D\bar{L})_{\mathrm{osc}} = -\frac{M}{(1 - e^2)^{3/2}} \left\langle \left.\frac{\d \Delta L}{\d t}\right|_{\mathrm{orb\,RR}} \right\rangle_{\mathrm{orb}} \nonumber \\
    &= M^2 \nu^2 y^{11} e^2\left(\frac{659}{30} + \frac{16}{5}e^2\right) \sigma(0,0,1,0,0,q-1) \, .
    \label{eq:meanL_correction}
\end{align}
Applying Eq.~\eqref{eq:dDyDe_of_dEL} then gives
\begin{subequations}
\label{eq:da4b4_osc}
\begin{align}
    (\delta a_4^{\mathrm{SS}})_{\mathrm{osc}} &= -e^2\left(\frac{659}{30} + \frac{16}{5}e^2\right) \sigma(0,0,1,0,0,q-1) \, ,  \\
    (\delta b_4^{\mathrm{SS}})_{\mathrm{osc}} &= -2(1 - e^2) (\delta a_4^{\mathrm{SS}})_{\mathrm{osc}}  \, .
\end{align}
\end{subequations}
These terms come from the orbital force changing the conservative oscillation of the orbital angular momentum and, as expected from their dependence on the direction of the periastron, they vanish at $e = 0$.  How the $\cos 2\psi$ and $\cos 2\psi_i$ terms are shared between this correction and the torque of Sec.~\ref{sec:theory:torques} depends on the coordinates in which the radiation-reaction force is written, and only their sum at fixed orbital elements is independent of the reaction-coordinate choice. For example, in the harmonic reaction coordinates~\cite{Iyer:1995rn} used in Ref.~\cite{Wang:2007ntb}, the orbit average of the mutual-spin torque differs from the corresponding part of Eq.~\eqref{eq:dS1RR_avg} for $e \neq 0$, but the factor $659/30 + 16 e^2/5$ of Eq.~\eqref{eq:meanL_correction} becomes $299/30 + 6 e^2/5$, so that the mutual-spin terms of their sum are unchanged.

\subsection{Complete 2PN spin-spin radiation-reaction coefficients}

Adding the two corrections of Eqs.~\eqref{eq:da4b4_RRST}~and~\eqref{eq:da4b4_osc} to Eq.~\eqref{eq:ab4SS_full_Klein}, we obtain the complete leading-order spin-spin coefficients
\begin{widetext}
\begin{subequations}
    \label{eq:ab4SS_full}
    \begin{align}
a_4^\mathrm{SS} = &
    \sigma \bigg(-\frac{247}{15}-\frac{223}{5} e^2-\frac{259}{40} e^4, \frac{721}{15}+\frac{649}{5} e^2+\frac{757}{40} e^4, -\frac{200}{3} e^2 - \frac{25}{2} e^4, \frac{254}{15}-16 q+\left(46-\frac{216}{5} q\right) e^2+\left(\frac{133}{20}-\frac{63}{10} q\right) e^4, \nonumber\\
	&  -\frac{722}{15}+48 q+\left(-130+\frac{648}{5} q\right) e^2+\left(-\frac{379}{20}+\frac{189}{10} q\right) e^4, \left(1 - q\right) \left( \frac{200}{3} e^2 + \frac{25}{2} e^4 \right) \bigg) \, , \\
b_4^\mathrm{SS} = &
    e^2 \sigma \bigg(-\frac{1981}{15}-\frac{1253}{6} e^2-\frac{155}{8} e^4, \frac{1881}{5}+\frac{1193}{2} e^2+\frac{445}{8} e^4, -\frac{1403}{10} - \frac{11243}{30} e^2 - \frac{6531}{160} e^4, \nonumber\\
	& \frac{2086}{15}-\frac{1876}{15} q+\left(\frac{658}{3}-\frac{595}{3} q\right)
   e^2+\left(\frac{81}{4}-\frac{37}{2} q\right) e^4,-\frac{1886}{5}+\frac{1876}{5} q + (-598+595 q) e^2+\left(-\frac{223}{4}+\frac{111}{2} q\right) e^4, \nonumber\\
   & \frac{421}{3} - \frac{2104}{15} q + \left(\frac{5624}{15}-\frac{1873}{5} q\right) e^2  + \left(\frac{3267}{80} - \frac{204}{5} q\right) e^4 \bigg) \, .
    \end{align}
\end{subequations}
\end{widetext}
Since $b_4^\mathrm{SS} \propto e^2$, there is no minimum eccentricity once the torque is included, and circular orbits remain circular at this PN order. At $e = 0$, $a_4^\mathrm{SS}$ reproduces the 2PN spin-spin coefficient of the frequency evolution of quasi-circular binaries with generic spins~\cite{Kidder:1995zr,Mikoczi:2005dn,Racine:2008kj,Khalil:2023kep}, whereas the uncorrected $\tilde{a}_4^\mathrm{SS}$ exceeded it by $\frac{1}{3} \Vert \bm{s}_{1\perp} - \bm{s}_{2\perp} \Vert^2$. At a common orbital state, however, both give the same rate of change of $M \omega = y^3 (1-e^2)^{3/2}$, which neither Eq.~\eqref{eq:dDyDe_of_ye_RRST} nor Eq.~\eqref{eq:da4b4_osc} affects.

When computing a waveform, Eq.~\eqref{eq:RR_eqs_no_SP} has to be integrated numerically. Its coefficients depend on $\uvec{L}$, $\bm{s}_1$ and $\bm{s}_2$, which precess on a timescale much shorter than that of radiation reaction, and following them directly would make the time steps very small. Instead, the precession can be treated analytically and the coefficients averaged over a precession cycle, so that only the slow radiation-reaction evolution has to be integrated~\cite{Klein:2021jtd,Morras:2025nlp,Morras:2026fho}. Applying the averaging procedure of Ref.~\cite{Morras:2026fho} to Eq.~\eqref{eq:ab4SS_full}, in which the $\cos 2\psi$ and $\cos 2\psi_i$ terms average to zero~\cite{Klein:2021jtd}, we obtain

\begin{widetext}
\begin{subequations}
    \begin{align}
        \av{a_4^\mathrm{SS}} = & \left[- \frac{247}{15} - \frac{223}{5} e^2 - \frac{259}{40} e^4\right] \av{s_\perp^2} + \left[\frac{14}{15} - 8 \delta q_S + \left(\frac{14}{5}-\frac{108}{5} \delta q_S \right) e^2+\left(\frac{7}{20 } -\frac{63}{20} \delta q_S\right) e^4\right] \left(s_1^2+s_2^2\right)\nonumber\\
        & + \left[-8 - \frac{108}{5} e^2 - \frac{63}{20} e^4\right] \delta q_A \left(s_1^2 - s_2^2\right)+\left[\frac{473}{15} + 12 \delta q_S + \left(85 + \frac{162}{5} \delta q_S\right) e^2+\left(\frac{497}{40}+\frac{189}{40} \delta q_S\right) e^4\right] \av{\chi_\mathrm{eff}^2} \nonumber\\
        & + \left[24 + \frac{324}{5} e^2 + \frac{189}{20} e^4\right] \delta q_A \av{\chi_\mathrm{eff} \delta \chi}  +\left[-\frac{1}{15} + 12 \delta q_S + \left( -\frac{1}{5} + \frac{162}{5} \delta q_S\right) e^2+\left(-\frac{1}{40} + \frac{189}{40} \delta q_S\right) e^4\right] \av{\delta \chi^2} , \\
        \av{b_4^\mathrm{SS}} = & e^2 \Bigg\{\left[-\frac{1981}{15} - \frac{1253}{6} e^2 - \frac{155}{8} e^4\right] \av{s_\perp^2}+\left[14-\frac{938}{15} \delta q_S + \left(21 - \frac{595}{6} \delta q_S\right) e^2+\left(\frac{7}{4} - \frac{37}{4} \delta q_S\right) e^4\right] \left(s_1^2+s_2^2\right)\nonumber\\
        &+\left[-\frac{938}{15} - \frac{595}{6} e^2 - \frac{37}{4} e^4\right] \left(s_1^2-s_2^2\right) \delta q_A+\left[\frac{3647}{15} + \frac{469}{5} \delta q_S + \left(\frac{2317}{6}+\frac{595}{4} \delta q_S\right) e^2+\left(\frac{289}{8} + \frac{111}{8} \delta q_S\right) e^4\right] \av{\chi_\mathrm{eff}^2} \nonumber\\
        & +\left[\frac{938}{5} + \frac{595}{2} e^2 + \frac{111}{4} e^4\right] \delta q_A \av{\chi_\mathrm{eff} \delta \chi}  + \left[-1+\frac{469}{5} \delta q_S + \left(-\frac{3}{2} + \frac{595}{4} \delta q_S\right) e^2+\left(-\frac{1}{8} + \frac{111}{8} \delta q_S \right) e^4\right] \av{\delta \chi^2} \Bigg\} ,
    \end{align}
    \label{eq:ab4SS_prec_avg}
\end{subequations}
\end{widetext}

\noindent where $\av{\cdot}$ denotes the precession average, and we have defined
\begin{subequations}
    \begin{align}
        \chi_\mathrm{eff} &= \uvec{L} \cdot (\bm{s}_1 + \bm{s}_2) \, , \\
        \delta\chi &= \uvec{L} \cdot \left( \bm{s}_1 - \bm{s}_2 \right) \, , \\
        s_\perp^2 &= \left \Vert \bm{s}_{1\perp} +  \bm{s}_{2\perp}  \right\Vert^2 = s^2 - \chi_\mathrm{eff}^2 \, , \\
        \delta q_S  &= q_1 + q_2 - 2 \, , \\
        \delta q_A  &= q_1 - q_2 \, .
    \end{align}
\end{subequations}

In the test-mass limit of a nonspinning body orbiting a Kerr black hole of dimensionless spin $\chi_1 = \Vert\bm{S}_1\Vert/m_1^2$, Eq.~\eqref{eq:ab4SS_prec_avg} reproduces all the $\mathcal{O}(\chi_1^2)$ terms at relative 2PN order of the secular evolution of the semilatus rectum and eccentricity computed in black-hole perturbation theory~\cite{Sago:2015rpa}, once the orbits are identified through their energy, axial angular momentum and Carter constant. Without the torque, neither evolution is reproduced for inclined orbits, and inclined circular orbits would not remain circular, contrary to Refs.~\cite{Kennefick:1995za,Ryan:1995xi}. This comparison does not test the $\cos 2\psi_i$ terms, which average out. For a test mass orbiting a body with a quadrupole moment, however, Appendix~B of Ref.~\cite{Flanagan:2007tv} gives the orbit-averaged rate of change of a Carter-type constant at fixed orientation of the periastron, before dropping the terms that depend on it. Expressed in terms of $\bar{L}$, and with the terms added in the erratum of Ref.~\cite{Flanagan:2007tv}, that rate agrees with Eq.~\eqref{eq:ab4SS_full} for any $q_1$, including its $\cos 2\psi_1$ terms, and differs from that of Eq.~\eqref{eq:ab4SS_full_Klein} by Eqs.~\eqref{eq:dDL} and~\eqref{eq:meanL_correction}. Both comparisons are detailed in Appendix~\ref{app:test_mass}.

\section{Impact of including radiation-reaction spin torques}
\label{sec:Impact}

To study the impact of the RR spin torque on the binary dynamics and on the emitted GWs, we include it in the \pyEFPEHM waveform model~\cite{Morras:2026fho,pyEFPEHM_repo}.

\pyEFPEHM is an inspiral-only PN waveform model including eccentricity, precession, and higher-order modes. It extends \pyEFPE~\cite{Morras:2025nlp} within the efficient fully precessing eccentric (EFPE) framework~\cite{Klein:2018ybm,Klein:2021jtd,Arredondo:2024nsl}. The orbital motion is described with the quasi-Keplerian parametrization and the spin precession with a multiple-scale analysis (MSA)~\cite{Chatziioannou:2017tdw}, so that only the precession-averaged RR equations of Eq.~\eqref{eq:RR_eqs_no_SP} need to be integrated numerically. These combine eccentric PN results (2.5PN for generic spins and 3PN for aligned ones) with quasi-circular corrections up to 4.5PN order and horizon absorption~\cite{Morras:2026fho,Alvaro-Diaz:2026acu}. All $(\ell,m)$ multipoles entering the GW amplitude up to 1PN order are included, and each $(\ell,m)$ multipole is analytically decomposed into harmonics $n$ of the mean anomaly, with amplitudes valid at arbitrary eccentricity~\cite{Morras:2025nbp}. The frequency-domain waveform is computed harmonic by harmonic with the stationary phase approximation, using shifted uniform asymptotics for the precession-induced modulations~\cite{Klein:2014bua}.

The correction of Sec.~\ref{sec:theory:meanL} depends on the direction of the periastron and averages to zero in Eq.~\eqref{eq:ab4SS_prec_avg}, so in \pyEFPEHM the corrections of Sec.~\ref{sec:theory} reduce to the RR spin torque. We include the RR spin torque through the coefficients of Eq.~\eqref{eq:ab4SS_prec_avg}, which replace the precession average of Eq.~\eqref{eq:ab4SS_full_Klein}. For comparison, we also use \pyEFPEHM without the torque, i.e., with the precession average of Eq.~\eqref{eq:ab4SS_full_Klein}, as in Ref.~\cite{Morras:2026fho}.

We do not include the torque in the evolution of the spins, where it enters at 4.5PN order, beyond the 4PN order of the quasi-circular precession equations included in \pyEFPEHM~\cite{Bohe:2012mr,Akcay:2020qrj,Khalil:2023kep}.

\subsection{Impact on the eccentricity evolution}
\label{sec:Impact:ecc_evol}

The most striking consequence of the RR spin torque is that it removes the spurious source of eccentricity associated with the in-plane spins~\cite{Klein:2010ti,Klein:2018ybm,Phukon:2019gfh,Phukon:2025yva}. Without the RR spin torque, Eq.~\eqref{eq:ab4SS_full_Klein:b4} and the leading-order coefficients~\cite{Peters:1964zz}
\begin{subequations}
\label{eq:a0b0}
\begin{align}
    a_0 =& \frac{32}{5} + \frac{28}{5} e^2  \, , \\
    b_0 =&  \frac{608}{15} e^2 + \frac{242}{15} e^4 \, ,
\end{align}
\end{subequations}
\noindent imply that, at leading order in $y$ and $e$, the precession-averaged eccentricity approaches the attractor
\begin{equation}
    e_\mathrm{att,no~RRST}^2 = \frac{5}{496} y^4 \av{\left\Vert \bm{s}_{1\perp} - \bm{s}_{2\perp}  \right\Vert^2} \, .
    \label{eq:eattr}
\end{equation}
For spins with $\Vert\bm{\chi}_i\Vert = \Vert\bm{S}_i\Vert/m_i^2 \leq 1$, we have $\Vert \bm{s}_{1\perp} - \bm{s}_{2\perp} \Vert \leq 1$, so this eccentricity is small, $e^2_{\mathrm{att,no~RRST}} \lesssim 0.01\, y^4$. It lies below $\av{e_{\mathrm{min,Klein}}^2}$ from Eq.~\eqref{eq:emin} by a factor $19/31$, because even though at $\av{e_{\mathrm{min,Klein}}^2}$ the precession-averaged squared eccentricity is stationary (i.e., $\d e^2/\d t = 0$), on the attractor it increases with $y$, which requires $\d e^2/\d t > 0$ and therefore $e^2 < \av{e_{\mathrm{min,Klein}}^2}$.

\begin{figure}[t!]
\centering  
\includegraphics[width=\columnwidth]{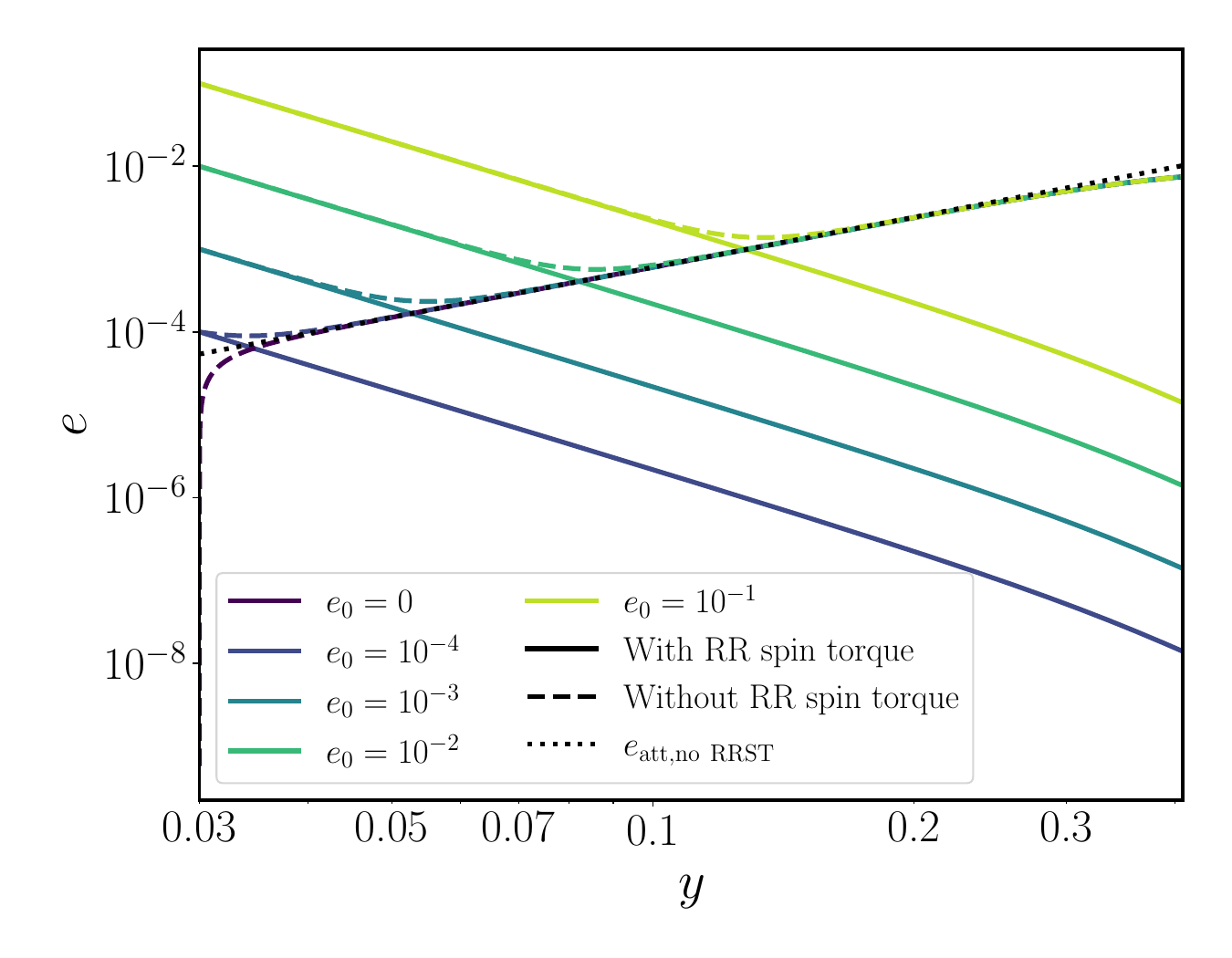}
\caption{\justifying Eccentricity $e$ versus the PN parameter $y$ in \pyEFPEHM with (solid) and without (dashed) the radiation-reaction (RR) spin torque, for $q = m_2/m_1 = 1/2$, initial spins $\bm{\chi}_{1,0} = -\bm{\chi}_{2,0} = [0.8, 0, 0]$ and initial eccentricities $e_0$ (colors) at $y_0 = 0.03$, up to the Schwarzschild-inspired innermost stable circular orbit (ISCO) cutoff, $y = 6^{-1/2}$. The dotted line is the attractor of Eq.~\eqref{eq:eattr}. With the torque, the binary with $e_0 = 0$ stays at $e = 0$, and cannot be seen in the log-log plot.
}
\label{fig:ecc_of_y_RRST_vs_noRRST}
\end{figure}

Fig.~\ref{fig:ecc_of_y_RRST_vs_noRRST} shows the eccentricity evolution in \pyEFPEHM with and without the RR spin torque for a binary with mass ratio $q = m_2/m_1 = 1/2$, initial dimensionless spins $\bm{\chi}_{1,0} = -\bm{\chi}_{2,0} = [0.8, 0, 0]$ (with $\bm{\chi}_i = \bm{S}_i/m_i^2$, in a frame where initially $\uvec{L} = [0,0,1]$), and different initial eccentricities $e_0$. Without the torque, the eccentricity approaches the attractor of Eq.~\eqref{eq:eattr}, and the initially circular binary becomes eccentric. With the torque, the eccentricity decays monotonically with $y$, and the initially circular binary remains circular.

\begin{figure}[t!]
\centering  
\includegraphics[width=\columnwidth]{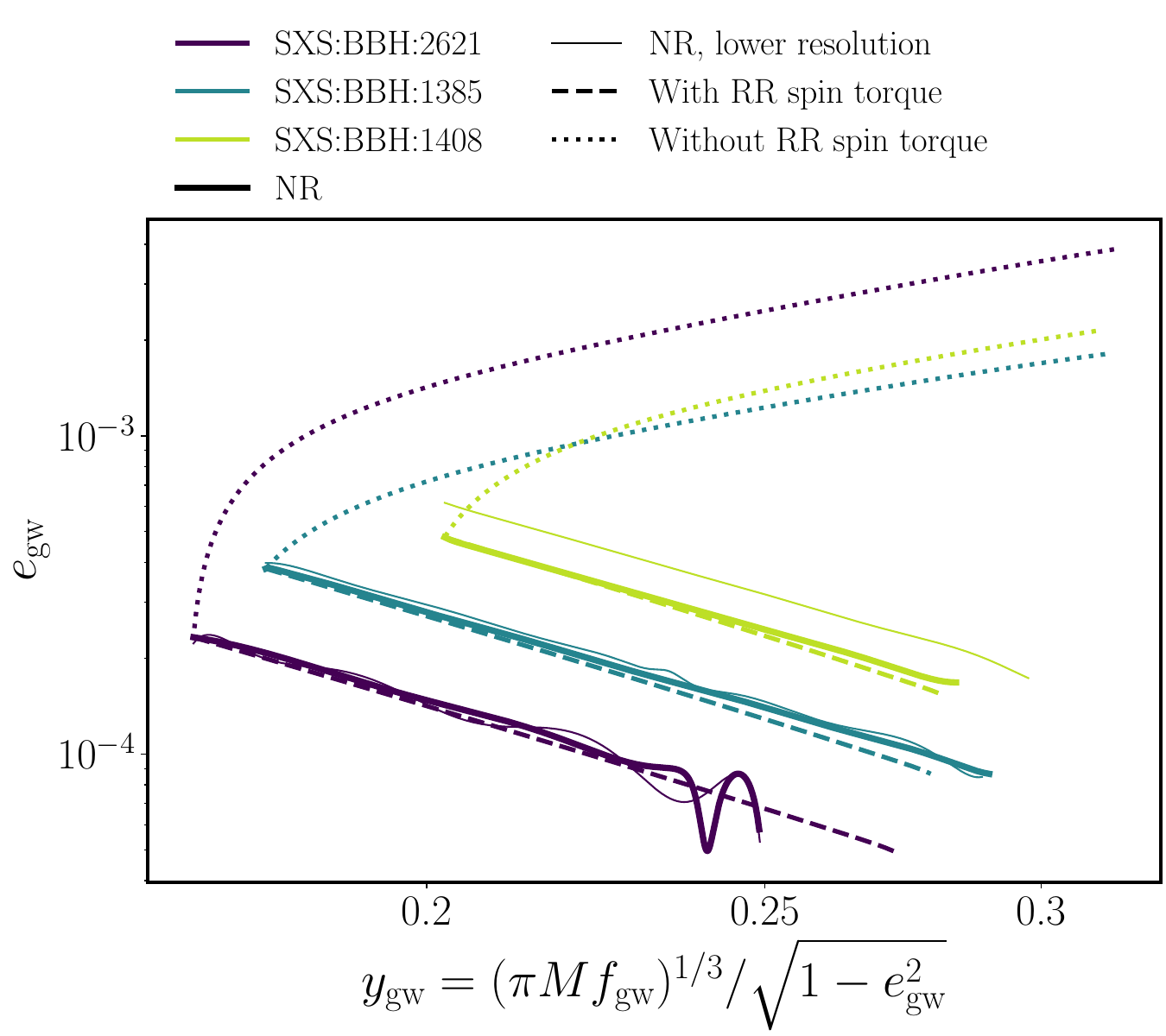}
\caption{\justifying Eccentricity $e_\mathrm{gw}$ versus $y_\mathrm{gw}$, both measured with \gweccentricity, for the NR simulations of Table~\ref{table:NRsims} at their highest (thick solid) and second-highest (thin solid) resolutions, and for \pyEFPEHM with (dashed) and without (dotted) the radiation-reaction (RR) spin torque. The initial eccentricity of \pyEFPEHM is chosen such that $e_\mathrm{gw}$ matches the highest NR resolution at the first NR point.
}
\label{fig:ecc_of_y_NR_RRST_quasicircular}
\end{figure}

\begin{table}[t!]
\begin{ruledtabular}
\begin{tabular}{lcccccccc}
SXS ID & $q$ & $\chi_1$ & $\chi_2$ & $\chi_\mathrm{eff}$ & $\av{X}$ & $y_\mathrm{gw,0}$ & $10^4 e_\mathrm{gw,0}$ & $N_\mathrm{orb}$ \\
\hline
2621 & 0.56 & 0.49 & 0.49 & $\phantom{-}0.04$ & 0.131 & 0.171 & 2.3 & 147 \\
1385 & 0.81 & 0.33 & 0.37 & $-0.01$ & 0.035 & 0.180 & 3.8 & 106 \\
1408 & 0.60 & 0.46 & 0.37 & $-0.17$ & 0.046 & 0.202 & 4.8 & \phantom{1}59 \\
\end{tabular}
\end{ruledtabular}
\caption{\justifying SXS simulations of Figs.~\ref{fig:ecc_of_y_NR_RRST_quasicircular} and~\ref{fig:defect_of_y_NR_RRST}~\cite{Scheel:2025jct}. For each simulation we list the SXS:BBH identification number, mass ratio $q = m_2/m_1$, spin magnitudes $\chi_1$, $\chi_2$ and effective spin $\chi_\mathrm{eff}$ at the reference time, precession average of $X \equiv \Vert \bm{s}_{1\perp} - \bm{s}_{2\perp} \Vert^2$ at the start of the \pyEFPEHM evolution, $y_\mathrm{gw}$ and $e_\mathrm{gw}$ at the first measured point of the highest resolution, and number of orbits $N_\mathrm{orb}$ after the reference time.}
\label{table:NRsims}
\end{table}

We test this prediction against the NR simulations of precessing binaries of Table~\ref{table:NRsims}, from the SXS catalog~\cite{Scheel:2025jct}. We choose simulations that start at relatively low frequencies where we expect the PN description to work best. To compare the same quantities in NR and \pyEFPEHM, and to avoid the gauge dependence of the eccentricity and of the orbital frequency, we measure both from the strain with \gweccentricity~\cite{Shaikh:2023ypz,Shaikh:2025tae}. We use its \texttt{AmplitudeFits} method, which locates the periastron and apastron passages from the extrema of the symmetric amplitude $(A^\mathrm{copr}_{2,2} + A^\mathrm{copr}_{2,-2})/2$ after subtracting a fitted secular trend. Here $A^\mathrm{copr}_{2,\pm 2}$ are the amplitudes of the coprecessing $(\ell, m) = (2, \pm 2)$ modes. The method then computes the eccentricity $e_\mathrm{gw}$ from the frequency $\omega_\mathrm{gw} =  (\omega^\mathrm{copr}_{2,2} - \omega^\mathrm{copr}_{2,-2})/2$ at those extrema. It also provides the orbit-averaged GW frequency $f_\mathrm{gw}$, from which we define $y_\mathrm{gw} = (\pi M f_\mathrm{gw})^{1/3}/(1 - e_\mathrm{gw}^2)^{1/2}$. When needed, \gweccentricity uses a low-pass filter on the coprecessing amplitude and frequency of the NR waveform to suppress rapid spin-induced oscillations while retaining the slower variation between periastron and apastron. Before applying the estimator, we subtract the GW memory from the NR strain, and for \pyEFPEHM we keep the $(2,2)$ harmonics with $n=-2,\ldots,6$ and taper the final $50M$. To compare the same systems, we determine the initial \pyEFPEHM eccentricity numerically so that when \pyEFPEHM's $f_\mathrm{gw}$ matches the initial $f_\mathrm{gw}$ of NR, their $e_\mathrm{gw}$ eccentricities are equal. The masses and spins of \pyEFPEHM are taken from the SXS metadata of the highest resolution at the reference time.

As shown in Fig.~\ref{fig:ecc_of_y_NR_RRST_quasicircular}, the measured eccentricity of \pyEFPEHM with the RR spin torque shows a similar decay to NR in these three cases. Without the torque, the eccentricity of \pyEFPEHM instead grows toward the attractor of Eq.~\eqref{eq:eattr}, and at the last common measurement it exceeds the NR value by factors of $\approx 10$--$40$. These NR comparisons show no sign of the residual eccentricity predicted without the RR spin torque. At very low eccentricities, especially close to merger, numerical error affects the extrema used by \gweccentricity, and $e_\mathrm{gw}$ can become unreliable. An example is the oscillation of SXS:BBH:2621 at $y_\mathrm{gw} \approx 0.24$, which differs between the two highest NR resolutions. In addition, due to the initial transients (junk radiation) of the NR simulations, different resolutions can correspond to slightly different binaries~\cite{Boyle:2019kee,Varma:2019csw,Scheel:2025jct}. SXS:BBH:1408 is an extreme example, with an $e_\mathrm{gw}$ larger by a nearly constant factor of $\approx 1.3$ at the second-highest resolution, but with the same decay. We match the initial eccentricity of \pyEFPEHM to the highest resolution, and we show $e_\mathrm{gw}$ up to the last point where it can be measured.

\subsection{Testing the radiation-reaction spin torque with the NR fluxes}
\label{sec:Impact:NR_fluxes}

In Sec.~\ref{sec:Impact:ecc_evol} we showed how including the RR spin torque in the PN expressions reproduces the eccentricity decay in the NR simulations. In this section we test with the same NR simulations the relation that the torque implies between the radiated energy and angular-momentum fluxes. To do this, we use the fact that for a circular orbit to remain circular, orbital energy and angular momentum have to be lost in a very specific ratio. At Newtonian order and $e = 0$, where $\D = M\, \d/\d t$, Eq.~\eqref{eq:dDyDe_of_dEL}, applied to the total rates of change of $E$ and $L$, gives
\begin{equation}
    \frac{\d e^2}{\d t} = \frac{2}{M \nu y^2} \left( \frac{\d E}{\d t} - \omega \frac{\d L}{\d t} \right) \, ,
    \label{eq:de2dt_e0}
\end{equation}
\noindent where we have used that $y = (M \omega)^{1/3}$ at $e = 0$. A circular orbit thus remains circular only if $\d E/\d t = \omega\, \d L/\d t$~\cite{LeTiec:2015kgg,Buonanno:2005xu}. In the adiabatic approximation, this condition follows from the first law of binary mechanics~\cite{LeTiec:2011ab,Friedman:2001pf}, established through 4PN order~\cite{Blanchet:2017rcn} and extended to aligned spins at linear order in the spins~\cite{Blanchet:2012at}. Without spins (NS), the binary loses the energy and angular momentum carried by the GWs, with fluxes $\mathcal{F}_E$ and $\bm{\mathcal{F}}_J$, so that the condition reads 
\begin{equation}
    \av{\omega\, \uvec{L} \cdot \bm{\mathcal{F}}_J - \mathcal{F}_E}^\mathrm{NS}_\mathrm{orb} = 0 \, .
    \label{eq:circularity_non_spinning}
\end{equation}
At linear order in spins, quasi-circular precessing binaries also satisfy this identity~\cite{Buonanno:2005xu}. However, at quadratic order we need to take into account the RR spin torque and, at the PN order considered in Sec.~\ref{sec:theory:torques}, circular orbits remain circular only if
\begin{align}
    \av{\omega\, \uvec{L} \cdot \bm{\mathcal{F}}_J - \mathcal{F}_E}_\mathrm{orb} &= \frac{\omega}{M} (\delta \D \bar{L})_\mathrm{RRST} \nonumber\\*
      &= \frac{\nu^2 y^{14}}{3} \av{\Vert \bm{s}_{1\perp} - \bm{s}_{2\perp} \Vert^2}_\mathrm{orb}  \, .
    \label{eq:circularity_RRST}
\end{align}

To test this expression with NR, we compute the left-hand side of Eq.~\eqref{eq:circularity_RRST} using the GW modes, defined as
\begin{align}
    h = h_+ - \rmi h_\times = \frac{1}{R} \sum_{\ell m} h_{\ell m}\, {}_{-2}Y_{\ell m} \, ,
    \label{eq:GW_modes}
\end{align}
\noindent with $R$ the distance to the source and ${}_{-2}Y_{\ell m}$ the spin-weighted spherical harmonics of spin weight $-2$. The energy and angular-momentum fluxes are then given by~\cite{Ruiz:2007yx}
\begin{subequations}
\label{eq:fluxes}
\begin{align}
    \mathcal{F}_E = \frac{1}{16 \pi} \sum_{\ell m} & \left| \dot{h}_{\ell m} \right|^2 , \\*
    \mathcal{F}_J^z = \frac{1}{16 \pi} \sum_{\ell m} & m \, \mathrm{Im}\left( h_{\ell m} \dot{h}^{*}_{\ell m} \right) , \\*
    \mathcal{F}_J^x + \rmi \mathcal{F}_J^y = \frac{\rmi}{32 \pi} \sum_{\ell m} & \sqrt{(\ell - m)(\ell + m + 1)} \nonumber \\* 
    & \quad \times \left( h^{*}_{\ell, m+1} \dot{h}_{\ell m} - h_{\ell m} \dot{h}^{*}_{\ell, m+1} \right) \, ,
\end{align}
\end{subequations}
\noindent where an asterisk denotes complex conjugation.

A simple interpretation of Eq.~\eqref{eq:circularity_non_spinning} can be made from the point of view of the radiation. For a mode that oscillates as $h_{\ell m} \propto \rme^{-\rmi \varpi t}$, we have that
\begin{equation}
    \omega \mathcal{F}_J^z - \mathcal{F}_E = \frac{\varpi \left( m \omega - \varpi \right)}{16 \pi} \left| h_{\ell m} \right|^2 \, ,
    \label{eq:spectral}
\end{equation}
\noindent and radiation that corotates with the binary ($\varpi = m \omega$) carries angular momentum and energy in the correct ratio for the orbit to stay circular, as expected from the fact that for a nonspinning circular binary at fixed frequency, the radiation field in a frame corotating with the binary is constant~\cite{Friedman:2001pf,Khairnar:2024rzs}.

To compute the left-hand side of Eq.~\eqref{eq:circularity_RRST} in the case of a precessing binary, we use that the modes decomposed about the radiation axis~\cite{Schmidt:2010it,OShaughnessy:2011pmr,Boyle:2011gg} resemble those of a nonprecessing binary, where we take as radiation axis the direction that maximizes the orbit average of $\sum_{\ell m} m^2 |\dot{h}_{\ell m}|^2$ when the modes are decomposed about it, which coincides with $\uvec{L}$ at leading order and which we also denote by $\uvec{L}$. Therefore, the pattern approximately corotates with the angular velocity of the binary,
\begin{equation}
    \bm{\omega} = \omega \uvec{L} + \uvec{L} \times \frac{\d \uvec{L}}{\d t} \, ,
    \label{eq:omega}
\end{equation}
\noindent whose component along $\uvec{L}$ is the orbital frequency $\omega$ in the minimal-rotation frame of $\uvec{L}$~\cite{Boyle:2011gg,Boyle:2013nka}. The precession term $\uvec{L} \times \d \uvec{L}/\d t$ and the components of $\bm{\mathcal{F}}_J$ perpendicular to $\uvec{L}$ are both of relative 1.5PN order~\cite{Kidder:1995zr}, so replacing $\omega \uvec{L}$ by the angular velocity of Eq.~\eqref{eq:omega} changes Eq.~\eqref{eq:circularity_RRST} only at relative 3PN order. Therefore, to study the radiation that does not corotate with the binary, we define the relative imbalance
\begin{equation}
    \mathcal{I} \equiv \frac{\av{\bm{\omega} \cdot \bm{\mathcal{F}}_J - \mathcal{F}_E}_\mathrm{orb}}{\av{\mathcal{F}_E}_\mathrm{orb}} \, .
    \label{eq:rel_imbalance_def}
\end{equation}

Using Eq.~\eqref{eq:circularity_RRST} and the leading-order (LO) energy flux $\av{\mathcal{F}_{E, \mathrm{LO}}}_\mathrm{orb} \simeq \frac{32}{5} \nu^2 y^{10}$~\cite{Peters:1963ux}, the RR spin torque predicts the relative imbalance
\begin{equation}
    \mathcal{I}_\mathrm{RRST} = \frac{5}{96} y^4 \av{\Vert \bm{s}_{1\perp} - \bm{s}_{2\perp} \Vert^2}_\mathrm{orb} \, .
    \label{eq:rel_imbalance_RRST}
\end{equation}

At leading order, the radiation that does not corotate and sources this imbalance is the part of the $(2, \pm 2)$ and $(2, 0)$ modes that is antisymmetric under reflection through the orbital plane. We split the modes into their symmetric (s) and antisymmetric (a) parts under this reflection,
\begin{equation}
    h^\mathrm{s,a}_{\ell m} = \frac{1}{2} \left[ h_{\ell m} \pm (-1)^\ell h^{*}_{\ell, -m} \right] .
    \label{eq:h_sa}
\end{equation}
The leading-order antisymmetric modes are sourced by the spin part of the current quadrupole in Eq.~\eqref{eq:reaction_multipoles:JS}~\cite{Kidder:1995zr,Boyle:2014ioa}, and are given by~\cite{Boyle:2014ioa}
\begin{subequations}
\label{eq:antisymmetric_modes}    
\begin{align}
    h^\mathrm{a}_{2, \pm 2} & =  \frac{\rmi}{2} | h_{22} | y^2 (\delta s_x \mp \rmi \delta s_y) \rme^{\mp \rmi \phi}  \, , \\
    h^\mathrm{a}_{20} &=  -\frac{\rmi}{\sqrt{6}} | h_{22} | y^2 (\delta s_x \cos{\phi} + \delta s_y \sin{\phi}) \, ,
\end{align}
\end{subequations}
\noindent where $\phi$ is the orbital phase such that $\dot{\phi} = \omega$, while $\delta s_x$ and $\delta s_y$ are the coprecessing frame components of the
spin combination $\bm{\delta s}=\bm{s}_1 - \bm{s}_2$, i.e.,
\begin{subequations}
\begin{align}
    \uvec{n}\cdot \bm{\delta s} &= \delta s_x \cos{\phi} + \delta s_y \sin{\phi} \, , \\
    (\uvec{L}\times\uvec{n})\cdot \bm{\delta s} &= -\delta s_x \sin{\phi} + \delta s_y \cos{\phi} \, .    
\end{align}
\end{subequations}
Introducing these modes into the relative imbalance formula of Eq.~\eqref{eq:rel_imbalance_def} with the fluxes of Eq.~\eqref{eq:fluxes}, and using that $(\delta s_x)^2 + (\delta s_y)^2 = \Vert \bm{s}_{1\perp} - \bm{s}_{2\perp} \Vert^2$, we find that these antisymmetric modes exactly reproduce Eq.~\eqref{eq:rel_imbalance_RRST}. The interpretation is that the antisymmetric modes carry away the angular momentum that the torque draws from the spins. The fluxes themselves do not depend on the torque, but without it, the same imbalance would make circular orbits eccentric, as in Eq.~\eqref{eq:emin}.

\begin{figure*}[t!]
\centering
\includegraphics[width=\textwidth]{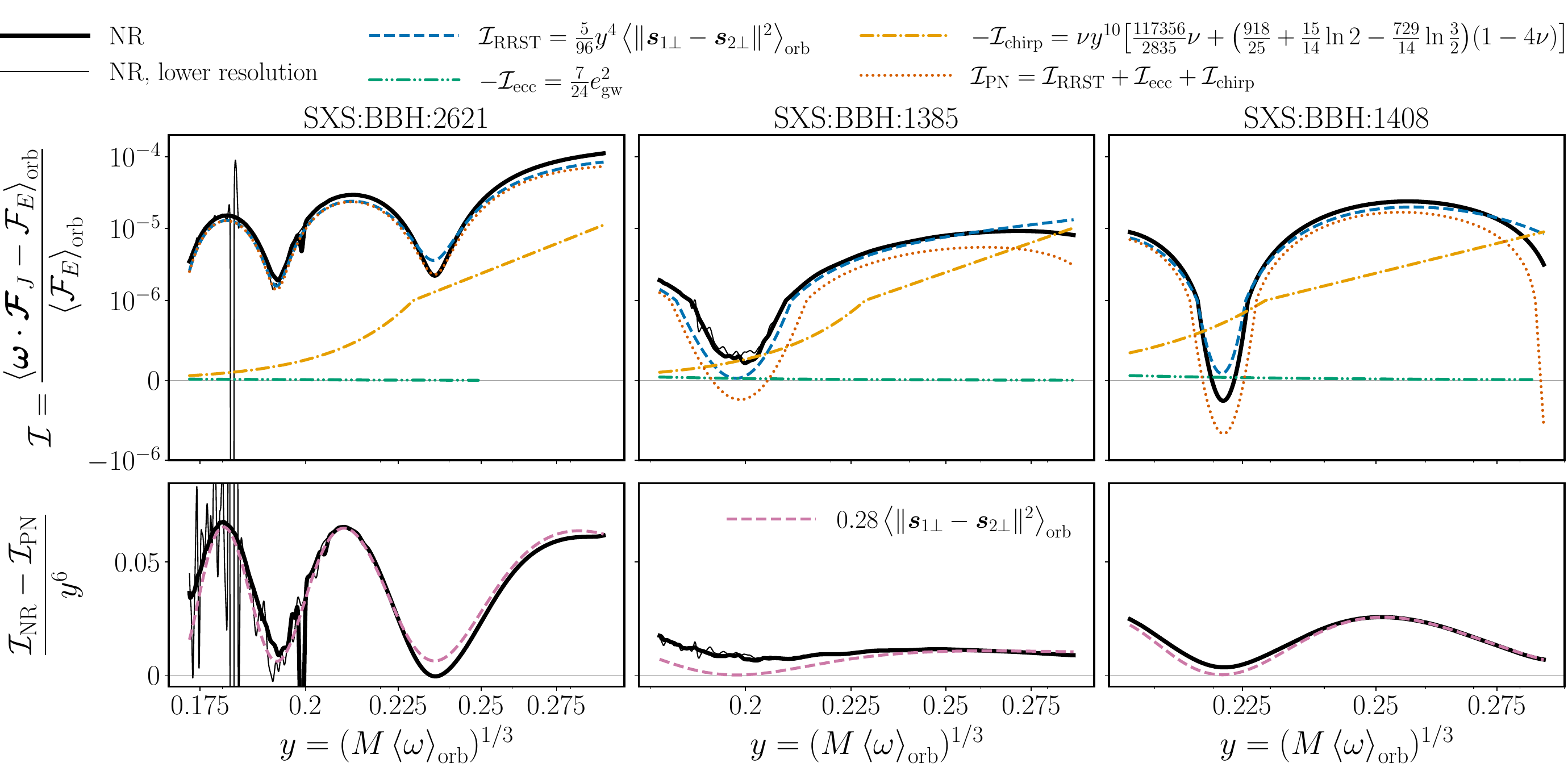}
\caption{\justifying Top panels: relative imbalance $\mathcal{I}$ of Eq.~\eqref{eq:rel_imbalance_def} versus $y = (M \av{\omega}_\mathrm{orb})^{1/3}$ for the NR simulations of Table~\ref{table:NRsims}, one per column ($\mathcal{I}_\mathrm{NR}$, thick solid), and its leading-order PN contributions: the radiation-reaction (RR) spin torque, $\mathcal{I}_\mathrm{RRST}$ of Eq.~\eqref{eq:rel_imbalance_RRST} (dashed); the eccentricity, $-\mathcal{I}_\mathrm{ecc}$ of Eq.~\eqref{eq:rel_imbalance_ecc} with the $e_\mathrm{gw}$ of the highest NR resolution in Fig.~\ref{fig:ecc_of_y_NR_RRST_quasicircular} (dash-double-dotted); the chirp, $-\mathcal{I}_\mathrm{chirp}$ of Eq.~\eqref{eq:I_chirp} (dash-dotted); and their sum $\mathcal{I}_\mathrm{PN}=\mathcal{I}_\mathrm{RRST}+\mathcal{I}_\mathrm{ecc}+\mathcal{I}_\mathrm{chirp}$ (dotted). The vertical axis is logarithmic, except for the linear range between $-10^{-6}$ and $10^{-6}$. Bottom panels: remainder $\mathcal{I}_\mathrm{NR} - \mathcal{I}_\mathrm{PN}$ divided by $y^6$ (thick solid), and $0.28 \av{\Vert \bm{s}_{1\perp} - \bm{s}_{2\perp} \Vert^2}_\mathrm{orb}$ (dashed), where $0.28$ is a fitted coefficient. In all panels, thin solid lines show the second-highest NR resolution, mostly hidden behind the highest one. For SXS:BBH:2621, the spikes of the second-highest resolution at $y \approx 0.18$ and the narrow dip of the highest one at $y \approx 0.2$ are numerical artifacts of their waveforms.
}
\label{fig:defect_of_y_NR_RRST}
\end{figure*}

To compute the imbalance from NR, we use the modes with $\ell \leq 8$ of the highest-resolution strain of the simulations of Table~\ref{table:NRsims}, extrapolated to future null infinity and including the memory~\cite{Scheel:2025jct,Mitman:2020bjf}, from two orbits after the reference time to three orbits before the peak of $\Vert h \Vert^2 \equiv \sum_{\ell m} |h_{\ell m}|^2$, so that the averages exclude the plunge. We compute the radiation axis $\uvec{L}$ from $\dot{h}$. In the minimal-rotation frame of $\uvec{L}$, we compute $\omega = \d \Phi/\d t$ from the phase $\Phi = -\arg(h^\mathrm{s}_{22})/2$ of the symmetric part of the $(2, 2)$ mode~\cite{Boyle:2014ioa}. We evaluate $\bm{\omega} \cdot \bm{\mathcal{F}}_J - \mathcal{F}_E$ at each time, so that the large orbital oscillations of the two fluxes cancel, and average it, together with $\mathcal{F}_E$, over the orbital phase with a fourth-order kernel built from a Gaussian with a standard deviation of one orbit~\cite{Wand:1994}, which we also denote by $\av{\cdot}_\mathrm{orb}$. For the PN prediction, we compute $\av{\Vert \bm{s}_{1\perp} - \bm{s}_{2\perp} \Vert^2}_\mathrm{orb}$ from the spins of the apparent horizons and the Newtonian orbital angular momentum of their coordinate trajectories~\cite{Scheel:2025jct}, averaged over an orbit, and match it to the waveform at equal orbital frequency. We compute the thin lines of Fig.~\ref{fig:defect_of_y_NR_RRST} in the same way from the strain, horizon spins and $e_\mathrm{gw}$ of the second-highest resolution, starting at the same time.

In the top panels of Fig.~\ref{fig:defect_of_y_NR_RRST} we see that the NR imbalance, $\mathcal{I}_\mathrm{NR}$, closely follows the PN prediction from the RR spin torque, which explains most of the imbalance in these precessing SXS simulations. However, the antisymmetric modes of Eq.~\eqref{eq:antisymmetric_modes} are not the only effect that breaks corotation. If the binary has orbital eccentricity, the harmonics that have $\varpi \neq m \omega$ also break it. To compute their contribution to the relative imbalance we use that, at Newtonian order, the only nonvanishing instantaneous modes are~\cite{Mishra:2015bqa}
\begin{subequations}
\label{eq:eccentric_modes}
\begin{align}
    h_{22} &= 4 \sqrt{\frac{\pi}{5}}\, M \nu\, \rme^{-2 \rmi \phi} \left[ \frac{M}{r} + \left( r \dot{\phi} + \rmi \dot{r} \right)^2 \right] , \\
    h_{20} &= 4 \sqrt{\frac{2 \pi}{15}}\, M \nu \left( \dot{r}^2 + r^2 \dot{\phi}^2 - \frac{M}{r} \right) \, ,
\end{align}
\end{subequations}
\noindent with $r$ and $\phi$ the orbital separation and phase, and $h_{2,-2} = h^{*}_{22}$. Introducing these modes into the relative imbalance formula of Eq.~\eqref{eq:rel_imbalance_def} with the fluxes of Eq.~\eqref{eq:fluxes} and $\bm{\omega} = \dot{\Phi} \uvec{L}$ computed at each time from the phase $\Phi = -\arg(h^\mathrm{s}_{22})/2$, as done for NR, and using the Keplerian orbit of Eq.~\eqref{eq:NewtonianOrbit} and the average of Eq.~\eqref{eq:orb_avg_def}, we find that
\begin{equation}
    \mathcal{I}_\mathrm{ecc} = -\frac{7}{24} e^2 + \ord{e^4} \, .
    \label{eq:rel_imbalance_ecc}
\end{equation}
For the simulations of Fig.~\ref{fig:defect_of_y_NR_RRST}, which have $e_\mathrm{gw} \lesssim 6 \times 10^{-4}$, this contribution is $\lesssim 10^{-7}$ in magnitude and negligible. Note that the numerator of Eq.~\eqref{eq:rel_imbalance_def} is, up to its sign, the helical flux of Ref.~\cite{Khairnar:2024rzs}, whose Newtonian eccentric calculation uses the mean motion for $\omega$ instead of $\dot{\Phi}$, which changes the coefficient of Eq.~\eqref{eq:rel_imbalance_ecc} from $-7/24$ to $-11/3$.

Another effect that breaks corotation is the fact that, at finite mass ratio, the binary inspirals and the amplitudes and relative phases of the GW modes change with time. Writing the symmetric part of the modes in the minimal-rotation frame of $\uvec{L}$ as $h^\mathrm{s}_{\ell m} = A_{\ell m}(t)\, \rme^{-\rmi m \Phi}$, Eqs.~\eqref{eq:fluxes} and~\eqref{eq:omega} give, for the fluxes $\mathcal{F}^\mathrm{s}_E$ and $\bm{\mathcal{F}}^\mathrm{s}_J$ of the radiation described by this part alone,
\begin{equation}
    \bm{\omega} \cdot \bm{\mathcal{F}}^\mathrm{s}_J - \mathcal{F}^\mathrm{s}_E = -\frac{1}{16 \pi} \sum_{\ell m} \left[ |\dot{A}_{\ell m}|^2 + m \omega\, \mathrm{Im}\left( A_{\ell m} \dot{A}^{*}_{\ell m} \right) \right] .
    \label{eq:growth}
\end{equation}
The first term in this expression comes from the change of the amplitude of the modes, while, since $\mathrm{Im}(A_{\ell m} \dot{A}^{*}_{\ell m}) = -|A_{\ell m}|^2\, \d \arg A_{\ell m}/\d t$, the second term comes from the drift of the phase of each mode relative to that of the symmetric $(2, 2)$ mode used to define $\Phi = -\arg(h^\mathrm{s}_{22})/2$. Therefore, this second term vanishes for the $(2,\pm 2)$ modes, since $A_{22}$ is real by the definition of $\Phi$. At leading order, the modes that contribute to the secular part of Eq.~\eqref{eq:growth}, i.e., to the chirp, are, up to constant phases~\cite{Kidder:2007rt},
\begin{subequations}
\label{eq:modes_LO}
\begin{align}
    A_{22} &= 8 \sqrt{\frac{\pi}{5}} M \nu y^2 \, , \\
    A_{20} &= \frac{5}{14 \sqrt{6}} A_{22} \, , \\
    A_{40} &= \frac{1}{504 \sqrt{2}} A_{22} \, , \\
    A_{21} &= \frac{1}{3} \delta\mu \, y \big[ 1 - \rmi \big( \tfrac{1}{2} + 2 \ln 2 \big) y^3 \big] A_{22} \, , \\
    A_{31} &= \frac{1}{12 \sqrt{14}} \delta\mu \, y \big[ 1 - \rmi \big( \tfrac{7}{5} + 2 \ln 2 \big) y^3 \big] A_{22} \, , \\
    A_{33} &= \frac{3}{4} \sqrt{\frac{15}{14}} \delta\mu \, y \big[ 1 - \rmi \big( \tfrac{21}{5} - 6 \ln \tfrac{3}{2} \big) y^3 \big] A_{22} \, ,
\end{align}
\end{subequations}
\noindent with $m_1\geq m_2$, $\delta \mu = \mu_1 - \mu_2 = \sqrt{1 - 4\nu}$,  $A_{\ell, -m} = (-1)^\ell A^{*}_{\ell m}$, and we have kept only the parts of each mode amplitude that contribute to the leading-order imbalance. The $(2, 0)$ and $(4, 0)$ modes come from the nonlinear memory, and the imaginary parts of the $(2, \pm 1)$, $(3, \pm 1)$ and $(3, \pm 3)$ modes, which make their phase drift, come from the tails. Inserting Eq.~\eqref{eq:modes_LO} in Eq.~\eqref{eq:growth}, with $16 \pi \av{\mathcal{F}_E}_\mathrm{orb} \simeq 8 \omega^2 |A_{22}|^2$ and $\D y = \frac{32}{5} \nu y^9$, we obtain the leading-order contribution of the chirp,
\begin{align}
    \mathcal{I}_\mathrm{chirp} = {} & - \left( 1 + \frac{25}{2352} + \frac{1}{1016064} \right) \left( \frac{32}{5} \nu y^5 \right)^2 \nonumber \\*
    & - \bigg[ \frac{8}{15} \left( \frac{1}{2} + 2 \ln 2 \right) + \frac{1}{420} \left( \frac{7}{5} + 2 \ln 2 \right) \nonumber \\*
    & \quad + \frac{243}{28} \left( \frac{21}{5} - 6 \ln \frac{3}{2} \right) \bigg] \nu \left( 1 - 4 \nu \right) y^{10} \nonumber \\*
    = {} & - \nu y^{10} \bigg[ \frac{117356}{2835}\, \nu + \bigg( \frac{918}{25} + \frac{15}{14} \ln 2 \nonumber \\*
    & \quad - \frac{729}{14} \ln \frac{3}{2} \bigg) \left( 1 - 4 \nu \right) \bigg] \, .     \label{eq:I_chirp}
\end{align}
The first line comes from the growth of the $(2, \pm 2)$ and of the $(2, 0)$ and $(4,0)$ memory modes, and it is quadratic in the inspiral rate $\D y$, while the second and third lines come from the phase drift of the $(2, \pm 1)$, $(3, \pm 1)$ and $(3, \pm 3)$ modes, which, even though linear in $\D y$, are numerically suppressed and dominate only at very unequal mass ratios $m_2/m_1 \lesssim 0.23$. Both terms are of higher order in radiation reaction than Eqs.~\eqref{eq:circularity_non_spinning} and~\eqref{eq:circularity_RRST}, which hold in the adiabatic approximation and do not include them. Note that this chirp term is always present, even for quasi-circular nonprecessing binaries. Nevertheless, since it enters the imbalance only at relative 5PN order~\cite{Khairnar:2024rzs}, at small orbital velocities it is much smaller than the 2PN imbalance due to the RR spin torque, and, as can be seen in Fig.~\ref{fig:defect_of_y_NR_RRST}, the chirp term becomes relevant close to merger and near the minima of $\av{\Vert \bm{s}_{1\perp} - \bm{s}_{2\perp} \Vert^2}_\mathrm{orb}$, where it makes the imbalance of SXS:BBH:1408 negative, as well as over most of the range of SXS:BBH:1385, which has the smallest $\av{\Vert \bm{s}_{1\perp} - \bm{s}_{2\perp} \Vert^2}_\mathrm{orb}$.

In the bottom panels of Fig.~\ref{fig:defect_of_y_NR_RRST} we show the result of subtracting all the PN contributions to the relative imbalance computed in this work ($\mathcal{I}_\mathrm{PN} = \mathcal{I}_\mathrm{RRST} + \mathcal{I}_\mathrm{ecc} + \mathcal{I}_\mathrm{chirp}$) from the NR imbalance. We observe that the remainder is generally positive and consistent with being a relative 3PN term whose size is correlated with $\av{\Vert \bm{s}_{1\perp} - \bm{s}_{2\perp} \Vert^2}_\mathrm{orb}$ (dashed lines), as expected for relative 1PN corrections to Eq.~\eqref{eq:rel_imbalance_RRST}, which include the next-to-leading-order RR spin torque that would have to be computed to describe the radiation-reaction dynamics at 3PN order. These positive corrections and the negative chirp term, which is of higher PN order, partly cancel each other. This is why, in the top panels of Fig.~\ref{fig:defect_of_y_NR_RRST}, $\mathcal{I}_\mathrm{RRST}$, which includes neither, generally follows $\mathcal{I}_\mathrm{NR}$ more closely than $\mathcal{I}_\mathrm{PN}$, which includes the chirp term. Subtracting the chirp term is nevertheless needed for the remainder to follow $\av{\Vert \bm{s}_{1\perp} - \bm{s}_{2\perp} \Vert^2}_\mathrm{orb}$ close to merger, where $\mathcal{I}_\mathrm{NR}$ falls below $\mathcal{I}_\mathrm{RRST}$ for SXS:BBH:1385 and SXS:BBH:1408.

\subsection{Impact on the waveform accuracy}
\label{sec:Impact:accuracy}

Without the RR spin torque, the evolution of $e^2$ lacks the term of Eq.~\eqref{eq:dDyDe_of_ye_RRST} at any eccentricity. In a circular binary, its absence produces the residual eccentricity of Sec.~\ref{sec:Impact:ecc_evol}, while in an eccentric binary, its absence makes the eccentricity decay toward this residual value instead of to zero. In both cases the change in eccentricity with respect to the evolution with the torque is small. However, the torque also induces a dephasing that accumulates over long inspirals. We first estimate the resulting dephasing analytically, and then quantify its impact on GW observations with mismatches.

\subsubsection{Dephasing}
\label{sec:Impact:accuracy:dephasing}

The analysis of GW detector data relies primarily on matching the measured strain against templates of the expected GW signals. A phase difference of $\ord{1\,\mathrm{rad}}$ can lead to a significant reduction in the match between a template and the signal. Consequently, GW detectors can be sensitive to accumulated phase differences of $\ord{1\,\mathrm{rad}}$, irrespective of the total number of cycles. Thus, even though high-PN-order effects, such as the RR spin torque studied here, introduce only small relative corrections to the binary's phase evolution, these corrections can accumulate over a sufficiently long inspiral, potentially producing an $\ord{1\,\mathrm{rad}}$ phase shift that may be detectable~\cite{Cutler:1992tc}.

To compute the leading dephasing, we combine Eq.~\eqref{eq:a0b0} with Eq.~\eqref{eq:RR_eqs_no_SP} and compare evolutions with and without Eq.~\eqref{eq:dDyDe_of_ye_RRST}. We use the same initial $y_0$, $e_0$, and phase, and hold $\av{\Vert\bm{s}_{1\perp}-\bm{s}_{2\perp}\Vert^2}$ fixed. At leading order in $y$ and $e$, the mean orbital phase with the torque exceeds that without it, at equal $y$, by
\begin{align}
    \Delta\lambda^\mathrm{LO}_\mathrm{RRST} =& \frac{25}{3072} \frac{\av{\left\Vert \bm{s}_{1\perp} - \bm{s}_{2\perp}  \right\Vert^2}}{\nu \, y_0} \Bigg\{\frac{145}{124}\left(1 - \frac{y_0}{y}\right)\nonumber\\
    & - \frac{63}{4216}\left[1 - \left(\frac{y_0}{y}\right)^{34/3}\right] + \ord{e_0^2}\Bigg\} + \ord{y} .
    \label{eq:dlambRRST_LO}
\end{align}

Since Eq.~\eqref{eq:dDyDe_of_ye_RRST} leaves the evolution of $M\omega$ at fixed eccentricity unchanged, models that assume quasi-circular orbits are not affected by the torque. At equal $y$ the dephasing comes both from the direct change in $\D y$ and from the eccentricity that builds up without the torque, while at equal $M\omega$ it comes only from the latter. The dephasing accumulates during the inspiral~\cite{Cutler:1992tc,Morras:2026fho,Alvaro-Diaz:2026acu} and can become arbitrarily large for a sufficiently long one (i.e., $\Delta \lambda^\mathrm{LO}_\mathrm{RRST} \to \infty$ as $y_0 \to 0$). Similarly, we observe that the dephasing becomes more important for unequal masses, formally diverging as $1/\nu$ as $\nu \to 0$ at fixed reduced-spin combination. Nevertheless, the numerical prefactor ($25/3072 \sim 8 \times 10^{-3}$) in front of Eq.~\eqref{eq:dlambRRST_LO} is very small, and a dephasing of $\ord{1 \, \mathrm{rad}}$ is favored by a long inspiral ($y_0 \ll 1$), unequal mass ratio ($\nu \ll 1/4$) and significant in-plane spins.

\begin{figure}[t!]
\centering  
\includegraphics[width=\columnwidth]{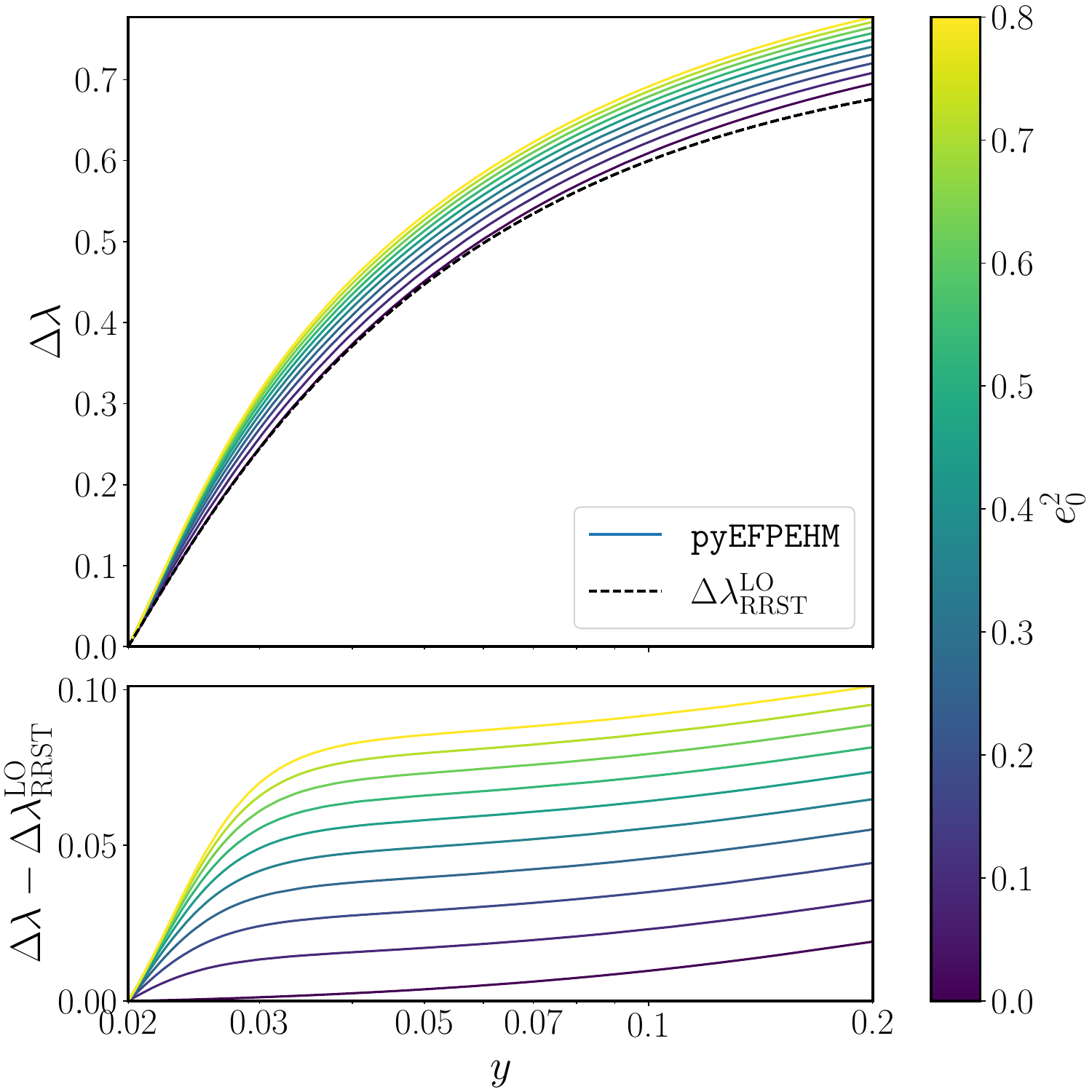}
\caption{\justifying Orbital dephasing $\Delta \lambda$, at equal $y$, between \pyEFPEHM with and without the radiation-reaction (RR) spin torque, for a binary with mass ratio $q = m_2/m_1 = 1/2$, initial spins $\bm{\chi}_{1,0} = -\bm{\chi}_{2,0} = [0.8, 0, 0]$, initial PN parameter $y_0=0.02$, and initial eccentricities $e_0^2 \in [0, 0.8]$ (colors), compared with the leading-order prediction of Eq.~\eqref{eq:dlambRRST_LO} for an initially circular binary (dashed). The bottom panel shows their difference.
}
\label{fig:DeltaLambda_EFPE_exp_of_y_no_RRST}
\end{figure}

Fig.~\ref{fig:DeltaLambda_EFPE_exp_of_y_no_RRST} compares the theoretical dephasing of Eq.~\eqref{eq:dlambRRST_LO} with the phase difference between \pyEFPEHM with and without the RR spin torque, for a binary with the same mass ratio and initial spins as in Fig.~\ref{fig:ecc_of_y_RRST_vs_noRRST}, and initial eccentricities $e_0^2 \in [0, 0.8]$. To compute Eq.~\eqref{eq:dlambRRST_LO}, we evaluate $\av{\Vert \bm{s}_{1\perp} - \bm{s}_{2\perp} \Vert^2} \simeq 0.36$ at $y_0$ with the MSA of \pyEFPEHM~\cite{Morras:2026fho} and keep it constant. For $e_0 = 0$, Eq.~\eqref{eq:dlambRRST_LO} closely reproduces the dephasing of \pyEFPEHM, with the residual growing approximately linearly with $y$, as expected from the $\ord{y}$ terms. Eccentricity changes the relative size of the dephasing only moderately, so Eq.~\eqref{eq:dlambRRST_LO} remains a useful estimate across the eccentricities shown in this example.

\subsubsection{Mismatch}
\label{sec:Impact:accuracy:mismatch}

A more quantitative measure of the impact of the torque than the dephasing is the mismatch~\cite{Sathyaprakash:1991mt,Finn:1992xs}, which we compute as in Ref.~\cite{Alvaro-Diaz:2026acu}. For two detector strains $h_1$ and $h_2$,
\begin{equation}
    \mathcal{MM}(h_1, h_2) = 1 - \frac{\langle h_1 | h_2 \rangle}{\sqrt{\langle h_1 | h_1 \rangle \langle h_2 | h_2 \rangle}} \, ,
    \label{eq:SimpleMisMatchDef}
\end{equation}

\noindent with the noise-weighted inner product
\begin{equation}
    \langle g | h \rangle = 4 \mathrm{Re}\left\{ \int_{f_\mathrm{min}}^{f_\mathrm{max}} \frac{\tilde{g}^{*}(f) \tilde{h}(f)}{S_n(f)} \, \d f \right\} \, ,
    \label{eq:InnerProdDef}
\end{equation}

\noindent where the tilde denotes the Fourier transform and $S_n$ is the one-sided power spectral density (PSD) of the detector noise.

Two signals with signal-to-noise ratio $\rho$ can be distinguished only if~\cite{Lindblom:2008cm}
\begin{equation}
    \mathcal{MM} \gtrsim \frac{N_p}{2 \rho^2} \, ,
    \label{eq:distinguishable_MM}
\end{equation}

\noindent with $N_p$ the effective number of parameters.

Part of the difference between two waveforms can, however, be absorbed by parameters that are not of physical interest~\cite{Thompson:2025hhc}. We therefore minimize $\mathcal{MM}$ over the coalescence time $t_c$, the effective polarization angle $\kappa$~\cite{Morras:2026fho}, the reference orbital phase $\lambda_0$, the initial mean anomaly $\ell_0$ and a common rotation $\phi_S$ of the in-plane spins. We denote the result by
\begin{equation}
    \overline{\mathcal{MM}}(h_1, h_2) = \min_{\substack{\lambda_0, t_c, \kappa,\\ \ell_0, \phi_S, \varphi}} \mathcal{MM}(h_1, h_2)  \, .
    \label{eq:MinMisMatchDef}
\end{equation}

We minimize analytically over $\kappa$ following Ref.~\cite{Harry:2016ijz}. This prescription takes the modulus of the complex overlap and thus also maximizes over a common Fourier phase $\varphi$ ($\tilde h_2(f) \to \rme^{\rmi\varphi}\tilde h_2(f)$ for $f>0$), distinct from $\lambda_0$ and $\kappa$ for a generic precessing waveform with higher modes. We minimize over $t_c$ with a fast Fourier transform followed by Brent's method~\cite{Brent:1973}, and over $\lambda_0$, $\ell_0$ and $\phi_S$ with Bayesian optimization~\cite{Jones1998,pybop_repo}, using 100 waveform evaluations per binary. We also check the original angles and keep the lowest mismatch found.

We compute mismatches using sensitivity curves representative of ground- and space-based detectors. In each case, the noise-weighted inner product of Eq.~\eqref{eq:InnerProdDef} is evaluated using the corresponding PSD, integrating over the frequency range where the detector is sensitive. We consider LIGO A+~\cite{KAGRA:2013rdx,ObservingScenariosPSDs} ($f \in [10, 2048]\,\mathrm{Hz}$), ET in its 10-km triangular configuration with high- and low-frequency interferometers~\cite{ET_PSDs_CoBA} ($f \in [1, 2048]\,\mathrm{Hz}$), and LISA with the noise model of Ref.~\cite{Robson:2018ifk}, including the Galactic confusion noise for a 4-yr mission ($f \in [10^{-4}, 1]\,\mathrm{Hz}$). The waveforms start when the frequency of the dominant harmonic, $\dot{\lambda}/\pi$, equals $f_\mathrm{min}$ (for LISA, at a higher frequency if needed, so that the leading-order duration does not exceed $4\,\mathrm{yr}$) and end at the Schwarzschild-inspired innermost stable circular orbit (ISCO) cutoff, $y = 6^{-1/2}$~\cite{Morras:2025nlp}. For each detector, we draw 1024 binaries uniformly in the logarithm of the chirp mass $\mathcal{M}_c$, in $1/q \in [1, 20]$, in the spin magnitudes $\chi_i \in [0, 1]$ and in $e_0 \in [0, 0.6]$, with isotropic spin directions and binary orientations, and with $\mathcal{M}_c \in [1, 10]\,M_\odot$ (LIGO A+), $[1, 100]\,M_\odot$ (ET) and $[10, 10^5]\,M_\odot$ (LISA).

\begin{figure}[t!]
    \centering
    \includegraphics[width=\columnwidth]{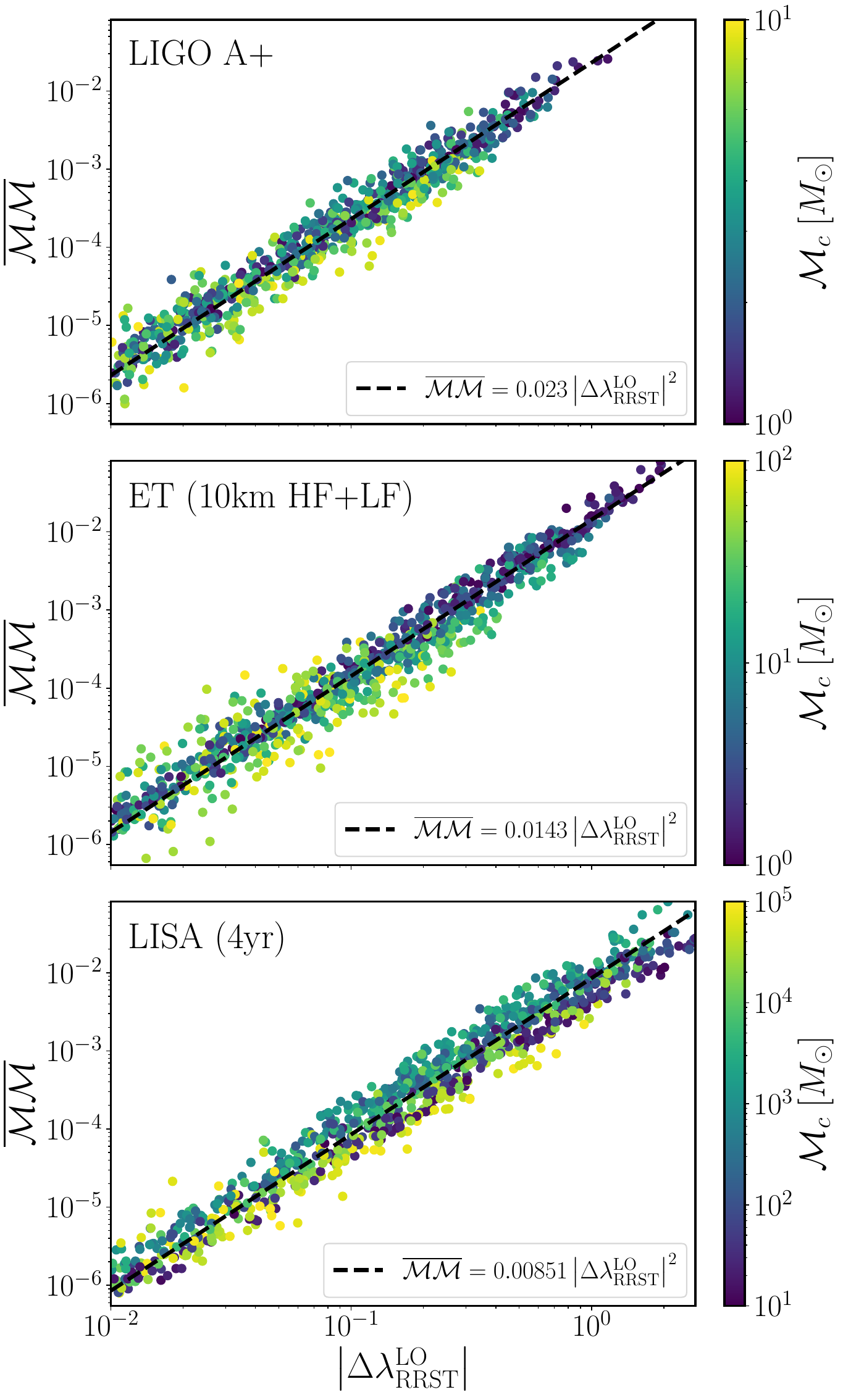}
    \caption{\justifying Minimized mismatch $\overline{\mathcal{MM}}$ between \pyEFPEHM waveforms with and without the radiation-reaction (RR) spin torque versus the leading-order dephasing $|\Delta\lambda^\mathrm{LO}_\mathrm{RRST}|$ of Eq.~\eqref{eq:dlambRRST_LO}, for LIGO A+ (top), ET (middle) and LISA (bottom), colored by chirp mass. Only samples with $|\Delta\lambda^\mathrm{LO}_\mathrm{RRST}|>10^{-2}$ are plotted. The dashed lines are $\overline{\mathcal{MM}} = C |\Delta\lambda^\mathrm{LO}_\mathrm{RRST}|^2$, with $\log C$ the median of $\log(\overline{\mathcal{MM}}/|\Delta\lambda^\mathrm{LO}_\mathrm{RRST}|^2)$ over those samples.
    }
    \label{fig:MM_absdeltalambda_3ifos_no_RRST_N_1024}
\end{figure}

Fig.~\ref{fig:MM_absdeltalambda_3ifos_no_RRST_N_1024} shows $\overline{\mathcal{MM}}$ between \pyEFPEHM waveforms with and without the RR spin torque against their estimated dephasing $|\Delta\lambda^\mathrm{LO}_\mathrm{RRST}|$, which we evaluate with Eq.~\eqref{eq:dlambRRST_LO}, from the initial PN parameter $y_0$ of each binary to the end of the analyzed band ($f_\mathrm{max}$ or the ISCO~\cite{Morras:2025nlp}). In all detectors, the mismatch broadly follows the quadratic trend $\overline{\mathcal{MM}} \approx C |\Delta\lambda^\mathrm{LO}_\mathrm{RRST}|^2$, with $C$ a detector-dependent constant. This quadratic scaling shows that the dephasing, and not the change in eccentricity itself, is what drives the difference between the waveforms, since the mismatch grows as the square of a small dephasing~\cite{Lindblom:2008cm} and Eq.~\eqref{eq:dlambRRST_LO} estimates this dephasing well (Sec.~\ref{sec:Impact:accuracy:dephasing}). Eq.~\eqref{eq:dlambRRST_LO} thus offers a simple criterion for when the RR spin torque is distinguishable, also for eccentric precessing binaries.

The mismatches are, however, mostly small. Over all 1024 binaries, their medians are $5 \times 10^{-5}$, $8 \times 10^{-5}$ and $2 \times 10^{-4}$ for LIGO A+, ET and LISA, respectively, and only $0.9\%$, $4\%$ and $7\%$ of the binaries have $\overline{\mathcal{MM}} > 10^{-2}$. By Eq.~\eqref{eq:distinguishable_MM}, this means that, for most of the binaries we consider, RR spin torques affect the analysis of GW detector data only at very high signal-to-noise ratios.

\section{Conclusion}
\label{sec:conclusion}

Until now, the 2PN orbit-averaged equations that describe precessing binaries without assuming quasi-circular orbits, derived in Refs.~\cite{Klein:2010ti,Klein:2018ybm}, predicted that the in-plane spins make even circular orbits eccentric. We have shown that this eccentricity is an artifact. These equations missed two effects of radiation reaction at 2PN order, which enter when the radiated total angular momentum is converted into the evolution of the mean orbital angular momentum. The first is the RR spin torque~\cite{Wang:2007ntb,Maia:2017yok}, through which part of the radiated angular momentum is drawn from the spins rather than from the orbit. The second is the change that radiation reaction causes in the spin-induced oscillation of the orbital angular momentum about its mean. The torque cancels the spin-induced source of eccentricity, so the evolution of $e^2$ becomes proportional to $e^2$ and circular orbits remain circular at this order. With both effects, the orbit-averaged equations are complete at 2PN order.

For circular orbits, the corrected equations recover the results derived assuming quasi-circular orbits. In the test-mass limit, their precession average reproduces the evolution of the semilatus rectum and eccentricity computed in black-hole perturbation theory~\cite{Sago:2015rpa}. The second effect changes only the terms that depend on the orientation of the periastron. With both effects, these terms agree with the test-mass rates of Ref.~\cite{Flanagan:2007tv}.

We have tested the torque with three NR simulations of precessing binaries, after including it in the \pyEFPEHM waveform model, in which the second effect averages out. We found both the decay of the eccentricity that the torque predicts and the imbalance between radiated angular momentum and energy that it requires. Without the torque, the eccentricity of \pyEFPEHM exceeds that of NR by factors of $\approx 10$--$40$ at the last common measurement. The imbalance, computed from the NR waveform modes, follows the leading-order prediction of the torque, including its modulation by the precession of the spins. Once the contributions of the chirp and of the eccentricity are also subtracted from the NR imbalance, the remainder is consistent with relative 1PN corrections to the torque prediction. The fluxes themselves do not depend on the torque, but without it this imbalance would make circular orbits eccentric, and the simulations show no such eccentricity growth.

Neither effect changes the evolution of the orbital frequency at fixed eccentricity, so models that assume quasi-circular orbits are not affected. In models that evolve the eccentricity, omitting the torque causes a dephasing. We derived this dephasing at leading order, and found that it grows as the squared difference of the reduced in-plane spins and as $1/(\nu y_0)$. It is therefore largest for long, unequal-mass inspirals with large in-plane spins. The mismatches between waveforms with and without the torque for LIGO A+, ET and LISA scale approximately as the square of this dephasing. For the binaries we considered, the median mismatch is $5 \times 10^{-5}$ for LIGO A+, $8 \times 10^{-5}$ for ET and $2 \times 10^{-4}$ for LISA. However, the mismatch exceeds $10^{-2}$ in $0.9\%$, $4\%$ and $7\%$ of the binaries, respectively.

All models and codes that use the 2PN spin-spin radiation-reaction coefficients of Refs.~\cite{Klein:2010ti,Klein:2018ybm}, such as those of Refs.~\cite{Klein:2021jtd,Arredondo:2024nsl,Morras:2025nlp,Phukon:2025yva,Singh:2025sww,Fumagalli:2025asw,Morras:2026fho}, contain the spurious eccentricity, and so do the studies of spin-induced eccentricity~\cite{Phukon:2019gfh} and the analytic phasing~\cite{Bhattacharyya:2025ehc} based on them. The spurious eccentricity is removed by replacing these coefficients with those of Eq.~\eqref{eq:ab4SS_full}, or with their precession average in Eq.~\eqref{eq:ab4SS_prec_avg}. Nearly circular precessing binaries can then also be evolved backward in time without the failure caused by the spurious eccentricity~\cite{Singh:2025sww}, as needed to relate the spins and eccentricity measured in band to those at formation. The corrected equations are also relevant beyond PN waveform models. Phenomenological~\cite{Planas:2025feq,Ramos-Buades:2026kbq} and effective-one-body~\cite{Gamboa:2024hli,Nagar:2024dzj,Gamba:2024cvy,Albanesi:2025txj,Gamboa:2026ybr} models, and hybrids of PN results with gravitational self-force~\cite{Honet:2025lmk} or NR~\cite{Paul:2024ujx,Sun:2024kmv} results, will need the in-plane spin terms of these equations, or the torque itself, to accurately describe the radiation-reaction dynamics of eccentric precessing binaries. In the test-mass limit, the precession average of the corrected equations agrees with black-hole perturbation theory, as their combination with self-force results requires.

For generic spins, the 2.5PN terms of the evolution equations of the orbital elements were already known~\cite{Arun:2009mc,Henry:2023tka,Morras:2026fho,Alvaro-Diaz:2026acu}, so with the two effects these equations are complete through that order. The first terms that remain unknown in them are the in-plane spin terms at 3PN order, where both effects enter at next-to-leading order. The imbalance of the NR fluxes can test the next-to-leading-order torque together with other corrections at that order, as in Sec.~\ref{sec:Impact:NR_fluxes}, where its remainder is already consistent with corrections of that order. The dependence of the two effects on the eccentricity has so far been checked only in the test-mass limit, and NR simulations of eccentric precessing binaries would test it for comparable masses. Unlike the terms of lower order, the 3PN terms cause a dephasing that does not grow with the length of the inspiral~\cite{Morras:2026fho}.

To our knowledge, the eccentric corrections to the spin-precession equations at 2.5PN order~\cite{Morras:2026fho} are then the only terms still missing for an orbit-averaged PN description of eccentric precessing binaries that becomes more accurate the earlier in the inspiral a signal is observed. Such a description is needed for the long signals of ET and LISA, in which the phase must be tracked over many cycles~\cite{Cutler:1992tc,Mangiagli:2018kpu}.

%%%%%%%%%%%%%%%%%%%%%%%%%
\section*{Acknowledgments}
%%%%%%%%%%%%%%%%%%%%%%%%%

We thank Nathan Johnson-McDaniel and Geraint Pratten for helpful discussion.
We thank Maria Haney for their helpful comments and suggestions as internal LIGO reviewer.
GM's research is supported in part by the European Research Council (ERC) Horizon Europe Synergy Grant “Making Sense of the Unexpected in the Gravitational-Wave Sky”, grant agreement no. GWSky–101167314.
Views and opinions expressed are those of the author only and do not necessarily reflect those of the European Union or the European Research Council. Neither the European Union nor the granting authority can be held responsible for them.
We acknowledge the computational resources provided by the Max Planck Institute for Gravitational Physics (Albert Einstein Institute), Potsdam, in particular, the Hypatia cluster.
This material is based upon work supported by NSF's LIGO Laboratory which is a major facility fully funded by the National Science Foundation.
This manuscript has LIGO document number P2600658.

\section*{Data Availability}

The version of the waveform model used here, along with scripts to reproduce the figures in this paper, will be publicly available upon publication at Ref.~\cite{pyEFPEHM_repo}. The Bayesian optimization code used for mismatch minimization is publicly available at Ref.~\cite{pybop_repo}. The numerical-relativity simulations used in this work are publicly available in the SXS catalog~\cite{Scheel:2025jct}.

%%%%%%%%%%%%%%%%%%%%%%%%%%%%%
\appendix
\section{Comparison with the test-mass limit}
\label{app:test_mass}
%%%%%%%%%%%%%%%%%%%%%%%%%%%%%

Here we detail the comparisons with the test-mass limit summarized at the end of Sec.~\ref{sec:theory}. The precession-averaged coefficients of Eq.~\eqref{eq:ab4SS_prec_avg} are compared with the black-hole perturbation theory results of Ref.~\cite{Sago:2015rpa}, and the loss of $\bar{L}$ at fixed orientation of the periastron with that implied by Ref.~\cite{Flanagan:2007tv}. These works describe an orbit by a semilatus rectum and an eccentricity defined from the turning points of the radial motion, whose relation to the $y$ and $e$ of our PN description has $\mathcal{O}(\chi_1^2)$ corrections at relative 2PN order. We therefore identify the orbits through their constants of motion. As in Sec.~\ref{sec:theory}, it is sufficient to retain the Newtonian and the leading $\mathcal{O}(\chi_1^2)$ terms of each expression, since only they contribute to the relative 2PN $\mathcal{O}(\chi_1^2)$ terms studied in this paper.

\subsection{Constants of motion in the test-mass limit}

At leading order in the mass ratio, $M \simeq m_1$, $\nu M \simeq m_2$, and the reduced spins of Eq.~\eqref{eq:mass_spin_defs} become $\bm{s}_1 \simeq \chi_1 \uvec{s}_1$ and $\bm{s}_2 \simeq 0$, so any spin of the small body does not contribute. The total angular momentum is dominated by $\bm{S}_1$, whose direction $\uvec{s}_1$ therefore stays fixed, while $\uvec{L}$ precesses around it. In terms already proportional to $\chi_1^2$ we may hold the inclination cosine $Y = \uvec{L} \cdot \uvec{s}_1$ fixed. The precession average in Eq.~\eqref{eq:ab4SS_prec_avg} thus reduces to an average over the orientation $\psi_1$ of the periastron, which removes the $\cos 2\psi_1$ terms of Eq.~\eqref{eq:ab4SS_full}.

A Kerr geodesic ($q_1 = 1$) has an axial angular momentum $\mathcal{L}_z$ and a Carter constant $\mathcal{C}$, which we take per unit test mass. To relate them to $\bar{L}$, we need the Newtonian limit of the geodesic motion in Cartesian coordinates. In the formal limit $M \to 0$ at fixed $\chi_1 M$, the Kerr metric in Boyer--Lindquist coordinates $(t, r_\mathrm{BL}, \theta_\mathrm{BL}, \varphi)$ [Eq.~(2) of Ref.~\cite{Sago:2015rpa}] is the flat metric in oblate spheroidal coordinates. The associated Cartesian coordinates share the Boyer--Lindquist azimuth, and have a radius $r$ and a polar angle $\vartheta$ from $\uvec{s}_1$ given by
\begin{subequations}
\label{eq:app:BL_to_Cartesian}
\begin{align}
    r \sin\vartheta &= \sqrt{r_\mathrm{BL}^2 + \chi_1^2 M^2} \, \sin\theta_\mathrm{BL} \, , \\*
    r \cos\vartheta &= r_\mathrm{BL} \cos\theta_\mathrm{BL} \, .
\end{align}
\end{subequations}
In these coordinates, the time-time component of the metric gives the Newtonian potential $-M r_\mathrm{BL}/(r_\mathrm{BL}^2 + \chi_1^2 M^2 \cos^2\theta_\mathrm{BL}) = {-M/r + V_\mathrm{SS}}$ through $\mathcal{O}(\chi_1^2)$, with $V_\mathrm{SS}$ of Eq.~\eqref{eq:reduced_SS_potential}. At this order, the geodesics are therefore the orbits of Sec.~\ref{sec:theory}, and the polar equation of motion, which contains $\mathcal{C}$ [Eqs.~(6) and~(10) of Ref.~\cite{Sago:2015rpa}], becomes
\begin{subequations}
\label{eq:app:Carter_Newtonian}
\begin{align}
    \mathcal{L}_z^2 + \mathcal{C} &= \Vert\bm{r} \times \bm{v}\Vert^2 + \chi_1^2 M^2 W \, , \label{eq:app:Carter_Newtonian:C} \\*
    W &= \frac{2 M}{r^3} (\uvec{s}_1 \cdot \bm{r})^2 - (\uvec{s}_1 \cdot \bm{v})^2 \, .
\end{align}
\end{subequations}
The left-hand side of Eq.~\eqref{eq:app:Carter_Newtonian:C} is conserved, so $W$ compensates for the oscillation of $L = \nu M \Vert\bm{r} \times \bm{v}\Vert$ described in Sec.~\ref{sec:theory:meanL}. The mean of $L$ over the true anomaly, Eq.~\eqref{eq:Lbar_def}, on the Keplerian orbit of Eq.~\eqref{eq:true_anomaly_Kepler} then gives, at linear order in $\chi_1^2$,
\begin{equation}
    \bar{L}^2 = (\nu M)^2 \left[\mathcal{L}_z^2 + \mathcal{C} - \chi_1^2 M^2 \av{W}_f\right] \, ,
    \label{eq:app:Lbar_Carter}
\end{equation}
\noindent with
\begin{equation}
    \av{W}_f = \frac{y^2}{2} (1 - Y^2) \left(1 - e^2 + e^2 \cos 2\psi_1\right) \, .
    \label{eq:app:W_mean}
\end{equation}

\subsection{Precession-averaged evolution}

Ref.~\cite{Sago:2015rpa} describes a Kerr geodesic by $v_\mathrm{BL} = 1/\sqrt{p_\mathrm{BL}}$, $e_\mathrm{BL}$ and $Y$, where $M p_\mathrm{BL}/(1 \pm e_\mathrm{BL})$ are the Boyer--Lindquist radii of the periastron and the apastron, and $Y = \mathcal{L}_z/\sqrt{\mathcal{L}_z^2 + \mathcal{C}}$ agrees with our $Y=\uvec{L} \cdot \uvec{s}_1$ up to spin-dependent corrections, which are not needed since $Y$ only enters terms that are already of $\mathcal{O}(\chi_1^2)$. At this order, Appendix~A of Ref.~\cite{Sago:2015rpa} gives, with $\hat{E} = 1 + E/(\nu M)$, $\hat{L} = \mathcal{L}_z$, $\hat{C} = \mathcal{C}$ and $q = \chi_1$ in its notation,
\begin{subequations}
\label{eq:app:BL_constants}
\begin{align}
    & E = -\tfrac{1}{2} \nu M (1 \! - \! e_\mathrm{BL}^2) v_\mathrm{BL}^2 \big[1 \! - \! \chi_1^2 Y^2 (1 \! - \! e_\mathrm{BL}^2) v_\mathrm{BL}^4\big] , \label{eq:app:BL_constants:E} \\*
    & \mathcal{L}_z^2 + \mathcal{C} = \frac{M^2}{v_\mathrm{BL}^2} \left[1 + 2 \chi_1^2 Y^2 (1 + e_\mathrm{BL}^2) v_\mathrm{BL}^4\right] \, . \label{eq:app:BL_constants:LC}
\end{align}
\end{subequations}
For nonresonant geodesics, the rates of Ref.~\cite{Sago:2015rpa} are averaged over the radial and polar motions of the geodesic, that is, over the orbit and over $\psi_1$, as in our orbital and precession averages. On a given geodesic, $\bar{L}$ depends on $\psi_1$ through $\av{W}_f$, so we insert Eq.~\eqref{eq:app:BL_constants:LC} into the average of Eq.~\eqref{eq:app:Lbar_Carter} over $\psi_1$. Equating the resulting $\bar{L}$ and the $E$ of Eq.~\eqref{eq:app:BL_constants:E} to those of Eq.~\eqref{eq:conservative_element_map}, evaluated in the test-mass limit, we find
\begin{subequations}
\label{eq:app:BL_map}
\begin{align}
    v_\mathrm{BL} &= y \left\{1 + \frac{\chi_1^2 y^4}{4} \left[1 - Y^2 + e^2 (1 + 3 Y^2)\right]\right\} \, , \\*
    e_\mathrm{BL}^2 &= e^2 \left[1 + \frac{\chi_1^2 y^4}{2} (1 - e^2) (1 + 5 Y^2)\right] \, .
\end{align}
\end{subequations}
Taking the time derivative of Eq.~\eqref{eq:app:BL_map}, using $\D y$ and $\D e^2$ from Eq.~\eqref{eq:RR_eqs_no_SP} with the coefficients of Eqs.~\eqref{eq:a0b0} and~\eqref{eq:ab4SS_prec_avg}, and writing the result in terms of $v_\mathrm{BL}$ and $e_\mathrm{BL}$, we recover the Newtonian and $\mathcal{O}(\chi_1^2 v_\mathrm{BL}^4)$ terms of Eqs.~(C2) and~(C3) of Ref.~\cite{Sago:2015rpa}.

\subsection{Evolution at fixed orientation of the periastron}

The comparison above is restricted to $q_1 = 1$ and does not test the $\cos 2\psi_1$ terms. We therefore also use Ref.~\cite{Flanagan:2007tv}, which considers a test mass in the Newtonian field of a body with spin $S_1 = \chi_1 M^2$ and mass quadrupole $Q = -q_1 \chi_1^2 M^3$ under the RR force at leading PN order. Its Carter-type constant per unit test mass, $\mathcal{K}$ [Eq.~(2.8) of Ref.~\cite{Flanagan:2007tv}], generalizes $\mathcal{L}_z^2 + \mathcal{C} + \chi_1^2 M E/\nu$ to any $q_1$, so that Eq.~\eqref{eq:app:Lbar_Carter} becomes
\begin{equation}
    \bar{L}^2 = (\nu M)^2 \left[\mathcal{K} + \frac{Q}{M} \left(\av{W}_f + \frac{E}{\nu M}\right)\right] \, .
    \label{eq:app:Lbar_K}
\end{equation}
Flanagan and Hinderer also define their semilatus rectum $p_\mathrm{FH}$ and eccentricity $e_\mathrm{FH}$ from radial turning points, but for their radial coordinate $r_\mathrm{FH}$ [Eq.~(2.11) of Ref.~\cite{Flanagan:2007tv}], which differs from $r_\mathrm{BL}$ at $\mathcal{O}(\chi_1^2)$. Appendix~B of Ref.~\cite{Flanagan:2007tv} gives the orbital average of $\d\mathcal{K}/\d t$ at a fixed angle $\xi_0 = \pi/2 - \psi_1$ between the periastron and the line of nodes [Eq.~(B33) of Ref.~\cite{Flanagan:2007tv}]. We take the part that does not depend on $\xi_0$ from its Eq.~(3.30), which contains the terms added in its first erratum, and the part that does, proportional to $Q e_\mathrm{FH}^2 (391/48 + 37 e_\mathrm{FH}^2/24) \sin^2\iota \cos 2\xi_0$, from Eq.~(B33). Here $\cos 2\xi_0 = -\cos 2\psi_1$, and $\iota$ is the inclination of Ref.~\cite{Flanagan:2007tv}, with $\cos\iota = Y$ at the order needed. We differentiate Eq.~\eqref{eq:app:Lbar_K} at fixed $\psi_1$ and $Y$, using Newtonian expressions in the terms proportional to $Q$. To express $p_\mathrm{FH}$ and $e_\mathrm{FH}$ in terms of $y$ and $e$, we match the constants of motion as in Eq.~\eqref{eq:app:BL_map}, now at fixed $\psi_1$. We use $\mathcal{K}$ and $E$ from Eqs.~(3.21) and~(3.22) of Ref.~\cite{Flanagan:2007tv}, restoring the factors of $M$ and $\nu$ that it sets to one. The result is
\begingroup\allowdisplaybreaks[0]\postdisplaypenalty=10000
\begin{align}
    \D\bar{L} =& - M^2 \nu^2 y^7 \Bigg\{ \frac{32}{5} + \frac{28}{5} e^2 \nonumber \\*
    & + \chi_1^2 y^4 \bigg[ (7 - Y^2) \left(\frac{1}{15} + \frac{1}{5} e^2 + \frac{1}{40} e^4\right) \nonumber \\*
    & - q_1 \bigg\{ (1 - 3 Y^2) \left(\frac{32}{5} + \frac{174}{5} e^2 + \frac{63}{10} e^4\right) \nonumber \\*
    & + (1 - Y^2) \left(\frac{200}{3} e^2 + \frac{25}{2} e^4\right) \cos 2\psi_1 \bigg\} \bigg] \Bigg\} \, ,
    \label{eq:app:DLbar}
\end{align}
\endgroup
\noindent which agrees for any $q_1$ with the test-mass limit obtained by differentiating $\bar{L}$ in Eq.~\eqref{eq:conservative_element_map} using $a_0$ and $a_4^\mathrm{SS}$ from Eqs.~\eqref{eq:a0b0} and~\eqref{eq:ab4SS_full}. Since the two corrections of Sec.~\ref{sec:theory} enter only through $\D\bar{L}$, this comparison also tests their contributions to $b_4^\mathrm{SS}$.

\FloatBarrier

\bibliography{Refs}

\end{document}